\documentclass[aps,prd,twocolumn,10pt,nofootinbib,floatfix,superscriptaddress,continuous]{revtex4-2}
\usepackage{amsmath,amssymb,mathtools,bm,booktabs,graphicx,mathrsfs}
\usepackage{xcolor}
\usepackage[T1]{fontenc}
\usepackage[utf8]{inputenc}
\usepackage{lmodern}
\usepackage{tikz}
\usetikzlibrary{arrows.meta,decorations.markings}
\definecolor{fnavy}{RGB}{31,59,115}
\definecolor{fred}{RGB}{178,24,43}
\definecolor{famberL}{RGB}{251,246,234}
\definecolor{famberD}{RGB}{226,166,72}
\tikzset{midarrow/.style={postaction={decorate},decoration={markings,mark=at position 0.6 with {\arrow{Stealth[length=4.5pt,width=3.5pt]}}}},
 bulkdots/.style={postaction={decorate},decoration={markings,mark=at position 0.3 with {\fill[fred] circle (1.7pt);},mark=at position 0.75 with {\fill[fred] circle (1.7pt);}}}}
\usepackage[colorlinks=true,citecolor=blue,linkcolor=blue,urlcolor=blue]{hyperref}
\hypersetup{colorlinks=true,citecolor=blue!60!black,urlcolor=blue!60!black,linkcolor=blue!60!black}
\newcommand{\dd}{\mathrm d}
\newcommand{\vol}{\int_{\mathcal M}\dd^4x\sqrt{-g}\,}
\newcommand{\surf}{\int_{\partial\mathcal M}}
\newcommand{\GB}{\mathcal G}

\definecolor{lime}{HTML}{A6CE39}
\DeclareRobustCommand{\orcidicon}{%
 \begin{tikzpicture}
 \draw[lime, fill=lime] (0,0)
 circle [radius=0.16]
 node[white] {{\fontfamily{qag}\selectfont \tiny ID}};
 \draw[white, fill=white] (-0.0625,0.095)
 circle [radius=0.007];
 \end{tikzpicture}
 \hspace{-2mm}
}
\newcommand\orcidDavid{{\href{https://orcid.org/0009-0006-8485-3140}{\orcidicon}}}

\begin{document}
\title{Modified gravity as a dissipative formulation of general relativity}
\author{David S. Pereira\orcidDavid\!\!}
\email{djpereira@ciencias.ulisboa.pt}
\affiliation{Departamento de F\'{i}sica, Faculdade de Ci\^{e}ncias da Universidade de Lisboa, Campo Grande, Edif\'{i}cio C8, P-1749-016 Lisbon, Portugal}
\affiliation{Instituto de Astrof\'{i}sica e Ci\^{e}ncias do Espa\c{c}o, Faculdade de Ci\^{e}ncias da Universidade de Lisboa, Campo Grande, P-1749-016 Lisbon, Portugal}

\begin{abstract}
We show that a broad class of modified theories of gravity follows from General Relativity (GR) by replacing Hamilton's variational principle with Herglotz's while keeping the complete Einstein action fixed. For a linear Herglotz law with integrating factor $\psi$, a boundary term in the Hamiltonian's formulation with current $V^\mu$ generates the bulk interaction $-V^\mu\partial_\mu\psi$. Formulations equivalent in GR can thus become inequivalent, and the field governing dissipation can itself become dynamical. A single gravitational Herglotz law suffices to recover Brans--Dicke gravity. We propose a generalization in which different contributions obey distinct Herglotz laws and the sum of their weighted fluxes is stationary. Dissipation confined to boundary terms then generates the regular derivative sectors of Horndeski and degenerate higher-order scalar--tensor theories, scalar--Gauss--Bonnet gravity and dynamical Chern--Simons gravity. For currents linear in scalar gradients with coefficients depending only on the scalars, the rank of the weight differentials bounds the number of positive kinetic directions. We also relate the dissipative weight non-minimally coupled to the Ricci scalar to scalar--tensor thermodynamics and gravitational-wave luminosity distances.
\end{abstract}

\maketitle

\section{Introduction}\label{sec:intro}

General relativity is built using the Einstein-Hilbert action and Hamilton's variational principle, which identifies physical histories, the spacetime configurations of the metric and matter fields that satisfy the field equations, as stationary points of the action. Almost every modified theory of gravity changes the first part, the action, and keeps the second. Scalar fields, curvature invariants, torsion, nonmetricity or derivative interactions are added to the action, which is then varied in the usual way \cite{Clifton:2011jh,Sotiriou:2008rp,DeFelice:2010aj,Capozziello:2011et,Joyce:2014kja,Nojiri:2017ncd,Heisenberg:2018vsk,Kobayashi:2019hrl,Langlois:2018dxi,Nojiri:2010wj,Bamba:2012cp,Bahamonde:2021gfp,Heisenberg:2023lru,CANTATA:2021asi,Avelino:2016lpj}, with the resulting theories usually being confronted with astrophysical and cosmological data \cite{Will:2014kxa,CosmoVerseNetwork:2025alb,Berti:2015itd,Ishak:2018his}. In this work we change the second part instead. We retain the complete Einstein-Hilbert action, including its boundary terms that will play an important role, and we replace Hamilton's principle with Herglotz's dissipative variational principle~\cite{Paiva:2021kuk}. By doing such we show that a large family of modified gravity theories follows from this change alone, so that modified gravity can be understood as a dissipative formulation of GR.

There exist several reasons that motivate this dissipative approach. This reading is suggested by the language in which modified gravity is already described. The matter stress tensor is known to be nonconserved in Rastall and $f(R,\text{Matter})$ gravity \cite{Rastall:1972swe,Harko:2011kv,Lacombe:2023pmx,Harko:2010mv,Katirci:2013okf,Harko:2014gwa,Harko:2014pqa,Harko:2015pma}. Moreover, energy diffusion between matter and the vacuum has been proposed as an origin of dark energy \cite{Josset:2016vrq}, and nonconservative theories of gravity have been reviewed as a class \cite{Velten:2021xxw}. Additionally, in the context of scalar-tensor theories, the scalar-field contribution to the field equations behaves as an imperfect fluid \cite{Faraoni:2018qdr,Nucamendi:2019uen} with a temperature and a shear viscosity \cite{Faraoni:2021lfc,Faraoni:2021jri,Giusti:2021sku,Miranda:2022wkz,Faraoni:2023hwu,Giardino:2023ygc,Gallerani:2024gdy,Bhattacharya:2024vbx,Pereira:2025dmk,Giusti:2026ymb,Miranda:2026ozq,Pereira:2026ccq,Pereira:2026hpi}, in the spirit of the first-order and causal theories of relativistic dissipation \cite{Eckart:1940te,Israel:1979wp,Banerjee:2026ulx} and of viscous cosmology \cite{Maartens:1995wt,Brevik:2017msy}. This description has been applied to scalar--tensor cosmology \cite{Miranda:2024dhw,Houle:2024sxs,Faraoni:2025fjq} and to the Minkowski limit of $R^2$ gravity \cite{yhxk-dd5w}. Gravitational waves propagating in such theories experience an additional friction set by the running of the Planck mass \cite{Saltas:2014dha,Bellini:2014fua,Belgacem:2017ihm,Lagos:2019kds,Pereira:2026xog,Pereira:2026cum}. Horizons, finally, behave as viscous membranes \cite{Price:1986yy,Kovtun:2004de}, and the Einstein equation itself can be derived as an equation of state \cite{Jacobson:1995ab,Eling:2006aw,Padmanabhan:2009vy}. 

The starting point is the fact that the Einstein action is not a unique functional of its bulk density. Part of its boundary structure is fixed by the variational problem where the York--Gibbons--Hawking term is required for a well-posed Dirichlet problem \cite{York:1972sj,Gibbons:1976ue}, and corners, null boundaries and asymptotic regions require their own surface terms, which also determine the charges and the covariant phase space of the theory \cite{Charap:1982kn,Hawking:1995fd,Hayward:1993my,Lehner:2016vdi,Regge:1974zd,Brown:1992br,Lee:1990nz,Iyer:1994ys,Wald:1999wa,Harlow:2019yfa}. The bulk and surface parts of the Einstein--Hilbert density are related holographically \cite{Mukhopadhyay:2006vu,Padmanabhan:2009vy}, and boundaries can carry edge modes that are pure gauge in the bulk \cite{Donnelly:2016auv,Freidel:2020xyx}. Beyond these required surface terms, the same complete action can be written with different bulk densities. Two such densities differ by a divergence, and the complete actions agree once the surface integral that cancels its flux is included. We call such a divergence, taken together with its cancelling surface integral, a boundary term. Boundary terms relate the different formulations of GR. The Einstein--Hilbert density $\sqrt{-g}\,R$ is linear in the second derivatives of the metric, and these can be collected into a divergence. What remains is the first-order Lagrangian density used by Einstein, which is quadratic in the Christoffel symbols and contains only first derivatives of the metric \cite{LandauLifshitz,Katz:1996nr}. Following its structure, we call it the $\Gamma\Gamma$ density. Being built from Christoffel symbols, it is not a scalar density and its value depends on the coordinates, but it gives the same Einstein equations, because the difference is a divergence. Boundary terms relate the Einstein--Hilbert density in the same way to the teleparallel and symmetric teleparallel densities of the geometrical trinity of gravity \cite{Aldrovandi:2013wha,BeltranJimenez:2017tkd,BeltranJimenez:2019esp} and to the canonical Lagrangian of the Arnowitt--Deser--Misner (ADM) formulation \cite{Arnowitt:1962hi}. They relate conformal frames \cite{Dicke:1961gz,Flanagan:2004bz,Casadio:2001ff}, they are the primitives of the Euler, Pontryagin and $\theta$ densities \cite{Myers:1987yn,Deruelle:2018vtt,Alexander:2009tp}, and they appear in quantum effective actions and anomalies \cite{Vassilevich:2003xt,Barvinsky:1994cg,Deser:1993yx,Duff:1993wm}. Hamilton's principle cannot see them. All representatives give the same field equations and the same symplectic structure \cite{Jacobson:1993vj,Iyer:1994ys}, and any field or reference structure that enters only through a boundary term is pure gauge.

Herglotz's variational principle generalizes Hamilton's by allowing the Lagrangian to depend on the action itself \cite{e19100535,BRAVETTI201717,deLeon:2022svf,deLeonLainz2019,Ciaglia_2018}. It is the variational principle of contact mechanics. It describes damped motion \cite{Caldirola,Kanai:1948dfb}, it has its own Noether theorems \cite{10.1063/1.1597419,Lazo_2019,Rivas:2025aoh}, and it has been extended to field theories \cite{Gaset:2019bss,Gaset:2022syg,Gaset:2022ibk,deLeon:2022hdv,deLeon:2024ztn,ExtendedMulticontact2026}. Here dissipation refers to this action dependence, not to microscopic irreversibility. A prescribed action dependence can represent the exchange with degrees of freedom that a description does not resolve, in the spirit of nonconservative and open-system effective actions \cite{Galley:2012hx,Galley:2014wla,Hu:2008rga,Salcedo:2025ezu}; a varied one makes the partner of the exchange a field of the theory, and this is the case developed here. The principle was first applied to gravity with the $\Gamma\Gamma$ density in Refs.~\cite{Lazo:2017udy,10.1063/1.5019936}, and covariant equations were obtained from the Einstein--Hilbert density in~\cite{Paiva:2021kuk}, after it was noted that the earlier equations hold only in particular coordinate systems. Action-dependent gravity has since been used to study static spherically symmetric objects and wormholes \cite{Fabris:2019qvy,Ayuso:2020vuu,Ayuso:2024kqx}, light propagation \cite{Piwnik:2023bdy}, and extensions of $f(R,T)$ and Brans--Dicke gravity, with $T$ the trace of the matter stress tensor \cite{Wazny:2026ywx,Wazny:2026spa}, and dynamical similarity has produced action-dependent descriptions of Einstein dynamics \cite{Sloan:2022exs,Sloan:2024kzb,Bell:2025kxx,Bell:2025ooq,mm8c-93v9,Bell:2026dmg}. In all these works the inequivalence under Herglotz's principle of Lagrangians that differ by a divergence has been treated as a restriction to be circumvented.

We will treat it instead as the source of gravitational physics. Boundary terms are exactly the part of the Einstein action that Hamilton's principle cannot see, and we show that Herglotz's principle sees them: a boundary term with current $V^\mu$ leaves the bulk interaction $-V^\mu\partial_\mu\psi$, where $\psi$ is the integrating factor, or weight, of the law of dissipation. Since the current may depend on the weight itself, a single complete action supports both principles. Under Hamilton's principle the weight only labels a representative of the Einstein action; under Herglotz's principle it is the integrating factor of the dissipation, and it becomes the additional field of modified gravity. For Herglotz equations linear in the action current and admitting an integrating factor, we show that the constrained variational principle reduces to an ordinary weighted action before any field equation is imposed. Interestingly, even when the weight is prescribed, diffeomorphism invariance enforces its dynamical equation wherever its gradient is nonzero, once the metric and matter equations hold.

Several consequences follow from this one identity. The formulations of GR become physically inequivalent. The $\Gamma\Gamma$, symmetric teleparallel, teleparallel and canonical densities produce interactions that depend on coordinates, a tetrad frame or a slicing, and they reproduce the boundary couplings that distinguish scalar--nonmetricity and scalar--torsion theories from scalar--curvature gravity, whereas the Einstein--Hilbert density is free of any reference structure. This explains the coordinate dependence found in the first Herglotz formulation of gravity, and it is why the rest of the paper is developed in the curvature formulation. The modifications of gravity then come at two levels. The boundary terms alone can generate derivative and topological interactions: when dissipation is confined to them, the Einstein--Hilbert and matter densities remain conservative, yet the scalar kinetic term, the regular derivative sectors of Horndeski and degenerate higher-order scalar--tensor (DHOST) theories, scalar--Gauss--Bonnet gravity (including the quadratic scalarization model), dynamical Chern--Simons gravity and the axion coupling of a gauge field all arise from terms that vanish identically in the Einstein action. The same construction yields the scalar--tensor interaction of regularized four-dimensional Gauss--Bonnet gravity directly in four dimensions, without dimensional continuation. Moreover, the two interactions that survive at constant scalar $\chi$, a nonminimal coupling $F(\chi)R$ and a potential $U(\chi)$, cannot come from boundary terms. They follow when the Ricci and vacuum densities carry weights of their own, $F$ and $\psi_\Lambda$, and with them come Brans--Dicke and general scalar--tensor theories. In vacuum, Brans--Dicke gravity with a nonzero constant parameter can even be written as an autonomous Herglotz theory, with a Lagrangian quadratic in the action current and no explicit scalar field.

Several independent laws give tensor--multi-scalar theories, and for currents linear in scalar gradients with coefficients depending only on the scalars, the number of healthy scalars is bounded by the number of independent laws. Different weights for different contributions are not a freedom introduced to reach these theories: keeping matter minimally coupled while gravity dissipates already requires two laws, and effective actions and local changes of scale lead to the same conclusion.

The dissipative reading also determines what these modifications do physically. A contribution whose scalar dependence enters only through its weight exchanges energy--momentum with the other contributions along its Herglotz covector. The covector of the Ricci contribution is the temperature vector of scalar--tensor thermodynamics. In cosmology it gives the running of the Planck mass, and for a gravitational wave it is the shear work done on the wave per unit of its energy, so that, in the two-derivative theory with minimally coupled matter, gravitational-wave luminosity distances measure the dissipation of the Ricci contribution but not that of the others. Finally, the return to GR is discontinuous: an Einstein solution on which all covectors vanish is still not GR, and the additional scalars can persist until Hamilton's principle is restored exactly.

The scalar--tensor theories recovered along the way are well known, and we do not claim new field equations for them; our results concern their common variational origin and the restrictions that this origin implies.

The paper has the following organization. Section~\ref{sec:seed} shows that boundary terms leave the dynamics of GR unchanged under Hamilton's principle. Section~\ref{sec:herglotz} introduces Herglotz's principle with one weight for the whole action, reduces it to a weighted ordinary action, shows how it activates the boundary terms, and derives the field equations. In Sec.~\ref{sec:independentlaws} different contributions to the action obey different laws, which allows dissipation to be confined to the boundary terms. Section~\ref{sec:origin} examines these terms themselves: their origin in the formulations of GR, in conformal frames, topological densities and quantum corrections, the properties that make the construction robust, and their dependence on the weight, which unifies the two principles. Sections~\ref{sec:examples} and \ref{sec:scalar} construct the curvature and scalar--tensor interactions. Section~\ref{sec:gwtransfer} derives the exchange of energy--momentum produced by dissipation and its observational signatures, Sec.~\ref{sec:unified} examines the recovery of GR, and Sec.~\ref{sec:conclusions} concludes. Technical derivations are collected in the appendices.

\section{Boundary terms under Hamilton's principle}\label{sec:seed}

We consider GR on a four-dimensional, oriented and time-oriented spacetime region $\mathcal M$ with piecewise smooth boundary $\partial\mathcal M$. The flux of a vector $X^\mu$ through the oriented boundary is the integral of the three-form $X^\mu\dd\Sigma_\mu$ obtained by contracting the spacetime volume form with $X^\mu$ and restricting it to $\partial\mathcal M$. This definition applies also to null faces. We write the metric surface terms explicitly for non-null faces, with the appropriate terms and data understood at joints and on null portions \cite{Hayward:1993my,Lehner:2016vdi,Brown:1992br,Wald:1999wa,Harlow:2019yfa}. We use the signature $(-+++)$, the curvature conventions of~\cite{Poisson:2009pwt}, $c=\hbar=1$ unless stated otherwise, and $\kappa=8\pi G$. We write $g=\det(g_{\mu\nu})$ and denote the Levi-Civita derivative by $\nabla_\mu$. The complete Einstein action reads
\begin{align}
 I_{\rm GR}&=\vol L_{\rm GR}+S_{\rm GR},\label{seed}\\
 L_{\rm GR}&=\frac{R-2\Lambda}{2\kappa}+L_m,\nonumber
\end{align}
where $R$ is the Ricci scalar, $\Lambda$ the cosmological constant and $L_m$ the Lagrangian of the matter fields $\zeta^A$. On each non-null face with outward unit normal $n^\mu$ and induced metric $h_{\mu\nu}$, the directed surface element is $\dd\Sigma_\mu=\epsilon n_\mu\sqrt{|h|}\,\dd^3x$, with $h=\det(h_{ij})$ and $\epsilon=n_\mu n^\mu$ equal to $-1$ on spacelike faces and $+1$ on timelike ones. We write $K=\nabla_\mu n^\mu$ for the trace of the extrinsic curvature.

The York--Gibbons--Hawking term \cite{York:1972sj,Gibbons:1976ue} is
\begin{equation}
 S_{\rm GR}=\frac{1}{\kappa}\surf\dd^3x\,\epsilon\sqrt{|h|}\,K .\label{GRsurface}
\end{equation}
It cancels the normal derivatives of the metric variation arising from the Ricci scalar when the induced metric $h_{ij}$ is fixed. Any surface terms required by the matter fields are left implicit. With this orientation Gauss's theorem reads $\vol\nabla_\mu X^\mu=\surf X^\mu\dd\Sigma_\mu$ for any smooth vector field $X^\mu$ with the requisite falloff if the region is noncompact.

There is, however, a freedom in the Einstein action that does not affect the variational problem. Let $V^\mu$ be a smooth vector built locally from the metric, the matter fields, additional scalars $\phi^a$ that do not appear in Eq.~\eqref{seed}, finitely many of their derivatives and, possibly, fixed reference data. Its form and coefficients are held fixed under variation, and it need not be conserved. Adding its divergence to the bulk density and subtracting its flux through the boundary gives
\begin{align}
 I_0[V]&=\vol\big(L_{\rm GR}+\nabla_\mu V^\mu\big)+S_{\rm GR}\nonumber\\
 &-\surf V^\mu\dd\Sigma_\mu\equiv I_{\rm GR}.\label{conservative}
\end{align}
The divergence together with the surface integral that cancels it is the boundary term, and $V^\mu$ is its current. Each choice of current gives a representative $I_0[V]$ of the same complete action.

Equation~\eqref{conservative} is an identity: it holds for every admissible history, before any equation of motion is imposed. The variation of $I_0[V]-I_{\rm GR}$ vanishes identically, including the variations of the normal, of the boundary measure and of the normal derivatives of the fields, and no boundary data beyond those of GR are needed. This distinguishes boundary terms from independent surface actions and from topological terms whose flux is not cancelled \cite{Dyer:2008hb,Padilla:2012ze,Harlow:2019yfa}. Since the scalars $\phi^a$ enter only through the boundary term, every functional derivative of the complete action with respect to them vanishes identically. The field equations of every representative are those of GR, and so are its canonical and covariant phase-space formulations. Because Eq.~\eqref{conservative} holds before any Legendre transformation, the canonical theory built from a representative, once the boundary term has been cancelled, is the canonical theory of GR \cite{Arnowitt:1962hi,HenneauxTeitelboim}. In covariant language a divergence shifts the presymplectic potential by the variation of a local form, which drops out of the symplectic form, so that the Hamiltonian generators of symmetries are unchanged \cite{Jacobson:1993vj,Lee:1990nz,Iyer:1994ys,Harlow:2019yfa}. The momenta conjugate to the $\phi^a$ are first-class constraints, which generate arbitrary changes of these fields. The additional scalars are thus pure gauge, and so is any reference structure on which $V^\mu$ depends. This is stronger than the familiar statement that a divergence leaves the bulk equations unchanged, since the complete action itself, and with it every functional derivative, is unchanged.

Hamilton's principle therefore distinguishes the equivalence class of the representatives $I_0[V]$, not its members. Section~\ref{sec:origin} will show that this class is large: it contains the different formulations of GR, its conformal frames, its topological terms and part of its quantum corrections. We first ask what a variational principle that does distinguish the representatives looks like.

\section{Herglotz's principle and the activation of boundary terms}\label{sec:herglotz}\label{sec:variation}

Hamilton's action can be generated by the equation $\dot z=L(q,\dot q,t)$, where $q$ is a generalized coordinate and $z$ the accumulated action, with $z(t_i)$ fixed. Herglotz replaced this equation by $\dot z=L(q,\dot q,z,t)$ and selected the histories with fixed endpoints $q(t_i)$ and $q(t_f)$ by the stationarity of $z(t_f)$ \cite{e19100535,BRAVETTI201717,deLeon:2022svf}. The resulting equations, with subscripts denoting partial derivatives of $L$,
\begin{equation}
 L_q-\frac{\dd L_{\dot q}}{\dd t}+L_zL_{\dot q}=0,
\end{equation}
describe damping: $L=\tfrac12m\dot q^2-U(q)-\gamma z$, for example, gives $m\ddot q=-U'-\gamma m\dot q$, with $\gamma$ the damping rate and $U'=\dd U/\dd q$. The action is thereby promoted from a functional of the history to a state variable. The space of coordinates, momenta and action carries a contact rather than a symplectic structure, and along the motion the energy is not conserved but changes at a rate set by the dependence on the action \cite{BRAVETTI201717,deLeonLainz2019,Ciaglia_2018}. Symmetries still produce conserved quantities, but only after multiplication by the factor $\exp(-\int L_z\dd t)$ \cite{10.1063/1.1597419,Lazo_2019}, which will reappear below as the weight of the action.

In field theory the action of a region is expressed as the flux of an \emph{action current} $s^\mu$ through its boundary \cite{Lazo:2017udy,10.1063/1.5019936,Paiva:2021kuk,Gaset:2022syg}. For an action-dependent Lagrangian linear in $s^\mu$ the Herglotz equation in the interior reads
\begin{equation}
 \nabla_\mu s^\mu=L+\lambda_\mu s^\mu,\label{law}
\end{equation}
where $L$ is the part of the Lagrangian independent of $s^\mu$, which we call the ordinary source, and $\lambda_\mu$ is the \emph{Herglotz covector}. We consider exact covectors \cite{Paiva:2021kuk,Gaset:2022syg,Gaset:2022ibk,deLeon:2022hdv}, for which Eq.~\eqref{law} admits a positive, dimensionless integrating factor $\psi$ on $\mathcal M$. We call it the \emph{weight} of the action and write
\begin{equation}
 \lambda_\mu=-\partial_\mu\ln\psi,\quad \nabla_\mu(\psi s^\mu)=\psi L.\label{weight}
\end{equation}
For a spatially homogeneous weight the ratio of its values at two times gives the transfer factor
\begin{subequations}
\begin{equation}
 \mathcal D(t,t_f)=\frac{\psi(t)}{\psi(t_f)}=\exp\left(\int_t^{t_f}\lambda_0\,\dd t'\right).\label{transferfactor}
\end{equation}
In mechanics, multiplying $\dot z=L-\gamma z$ by $\psi=e^{\gamma t}$ gives $\dd(\psi z)/\dd t=\psi L$, so that
\begin{equation}
 z(t_f)=\mathcal D(t_i,t_f)\,z(t_i)+\int_{t_i}^{t_f}\mathcal D(t,t_f)\,L\,\dd t.\label{mechanicalreduction}
\end{equation}
\end{subequations}
Here $\mathcal D(t,t_f)=e^{-\gamma(t_f-t)}$. The first term is fixed by the initial data, so stationarity of the final action gives the Euler--Lagrange equations of the Caldirola--Kanai Lagrangian $e^{\gamma t}L$ \cite{Caldirola,Kanai:1948dfb}. A negative $\lambda_0$ attenuates earlier contributions and a positive one amplifies them.

A constant rescaling of $\psi$ leaves both the covector and the transfer factor unchanged. The same weighting underlies the passage between contact and symplectic descriptions used in dynamical similarity \cite{Sloan:2024kzb,Bell:2025kxx,mm8c-93v9}. We call Eq.~\eqref{law} with a given weight a \emph{law of dissipation}, or simply a law, and we call a theory dissipative when its Herglotz covector is nonzero on some history.

\subsection{Boundaries in Herglotz's principle}\label{sec:reduction}

What becomes of the boundary terms of GR when we replace Hamilton's principle by Herglotz's? We will first consider a single law of dissipation for the whole Einstein action \eqref{conservative}. Together with the Ricci scalar we keep the York--Gibbons--Hawking term, and together with the divergence of $V^\mu$ we keep the surface integral that cancels it. The Herglotz equation then reads
\begin{equation}
 \begin{aligned}
 \nabla^\mu s_\mu
 &=L_{\rm GR}+\nabla_\mu V^\mu+\lambda_\mu s^\mu+\epsilon\left(\frac{K}{\kappa}-n_\mu V^\mu\right)
 \delta_{\partial\mathcal M} .
 \end{aligned}\label{singlelaw}
\end{equation}
Here $\delta_{\partial\mathcal M}$ is the Dirac delta on the boundary, normalized on the non-null faces of Sec.~\ref{sec:seed} so that for any smooth function $f$ (see~\cite{Saharian:2003dr} for more details)
\begin{equation}
 \vol f\,\delta_{\partial\mathcal M}
 =\surf\dd^3x\,\sqrt{|h|}\,f .\label{surfacedelta}
\end{equation}
One may equivalently distribute the surface terms over a thin layer just inside $\partial\mathcal M$ and take the limit of vanishing thickness after integration. We evaluate the flux of $s^\mu$ at the outer edge of the layer, so that both surface contributions are included in full.

Integrating Eq.~\eqref{singlelaw} and applying Gauss's theorem to $s^\mu$ we obtain
\begin{equation}
 \surf s^\mu\dd\Sigma_\mu
 =I_{\rm GR}+\vol\lambda_\mu s^\mu .\label{unweightedflux}
\end{equation}
The divergence of $V^\mu$ and its surface integral have cancelled, just as under Hamilton's principle. The last term, however, still depends on $V^\mu$ through the action current $s^\mu$. To eliminate the action current we proceed as in mechanics. Multiplying Eq.~\eqref{singlelaw} by $\psi$ and using $\psi\lambda_\mu=-\partial_\mu\psi$ gives
\begin{equation}
 \begin{aligned}
 \nabla_\mu(\psi s^\mu)
 &=\psi\left(L_{\rm GR}+\nabla_\mu V^\mu\right)\\
 &\quad+\epsilon\psi\left(\frac{K}{\kappa}-n_\mu V^\mu\right)
 \delta_{\partial\mathcal M} .
 \end{aligned}\label{weightedlaw}
\end{equation}
For given fields Eq.~\eqref{weightedlaw} fixes the total flux of $\psi s^\mu$, although the current itself is determined only up to shifts $s^\mu\to s^\mu+u^\mu$ with $\nabla_\mu(\psi u^\mu)=0$ \cite{HenneauxVector}.

We therefore take the weighted flux as the action to be made stationary, $\delta\mathcal A=0$, subject to Eq.~\eqref{singlelaw} and the prescribed boundary data. Applying Gauss's theorem to $\psi s^\mu$ and using Eqs.~\eqref{surfacedelta} and \eqref{weightedlaw}, we obtain
\begin{subequations}
\begin{align}
 \mathcal A&=\surf\psi s^\mu\dd\Sigma_\mu\label{finalaction}\\
 &=\vol\nabla_\mu(\psi s^\mu)\nonumber\\
 &=\vol\psi L_{\rm GR}+\frac1\kappa\surf\dd^3x\,\epsilon\sqrt{|h|}\,\psi K\nonumber\\
 &+\vol\psi\nabla_\mu V^\mu-\surf\psi V^\mu\dd\Sigma_\mu.\label{weightedcomplete}
\end{align}
\end{subequations}
The same weight now multiplies $R$ and $K$. The weighted form of Eq.~\eqref{GRsurface}, which we denote by $S_{\rm GR}[\psi]$, is precisely the York--Gibbons--Hawking term for $I_R[\psi]=(2\kappa)^{-1}\vol\psi R$ in scalar--tensor gravity \cite{Dyer:2008hb,Padilla:2012ze}. With $h_{ij}$ and $\psi$ fixed on each smooth non-null face, the two surface variations cancel,
\begin{equation}
 \begin{aligned}
 \left.\delta_g I_R[\psi]\right|_{\partial\mathcal M}
 &=-\frac1\kappa\surf\dd^3x\,\epsilon\sqrt{|h|}\,\psi\,\delta K\\
 &=-\delta_g S_{\rm GR}[\psi].
 \end{aligned}\label{Riccisurfacevariation}
\end{equation}
The normal derivatives of the metric, fixed in Ref.~\cite{Paiva:2021kuk}, can therefore be left free in the Ricci sector.

The divergence of $V^\mu$ and its surface integral also carry the same weight. Do they still cancel as in Eq.~\eqref{conservative}? Since
\begin{subequations}
\begin{equation}
 \psi\nabla_\mu V^\mu=-V^\mu\partial_\mu\psi+\nabla_\mu(\psi V^\mu),\label{productrule}
\end{equation}
we have
\begin{align}
 \vol\psi\nabla_\mu V^\mu
 &=-\vol V^\mu\partial_\mu\psi\nonumber\\
 &\quad+\surf\psi V^\mu\dd\Sigma_\mu .\label{sectorbalance}
\end{align}
\end{subequations}
The flux in Eq.~\eqref{sectorbalance} cancels the surface integral of $-\psi V^\mu$ in Eq.~\eqref{weightedcomplete} on every history, so their variations cancel as well. What remains is the central result of this paper. A boundary term whose contribution to the complete Einstein action vanishes identically generates the bulk interaction
\begin{equation}
 L_{\rm act}=-V^\mu\partial_\mu\psi=\psi\lambda_\mu V^\mu .\label{activationsource}
\end{equation}
It is through this interaction that fields entering GR only through a boundary term can acquire dynamics.

Eliminating the action current therefore gives the reduced action
\begin{equation}
 I_H[V]=\vol\big(\psi L_{\rm GR}+L_{\rm act}\big)+S_{\rm GR}[\psi].\label{master}
\end{equation}
The reduction holds on every trial history satisfying Eq.~\eqref{singlelaw} and the prescribed boundary data. Thus, before imposing the metric, matter or scalar equations, we have
\begin{equation}
 \mathcal A=I_H[V],\qquad
 \delta\mathcal A=\delta I_H[V],\label{actionequivalence}
\end{equation}
where the variation of $\mathcal A$ preserves Eq.~\eqref{singlelaw}. The usual variation of $I_H[V]$, including variation of the weight, is therefore valid provided each admissible field variation admits a compatible variation of $s^\mu$. We obtain the bulk equations from variations of compact support. If an interaction leaves normal derivatives of the variations on the boundary, we include in its Herglotz law the surface term required by the chosen boundary data.

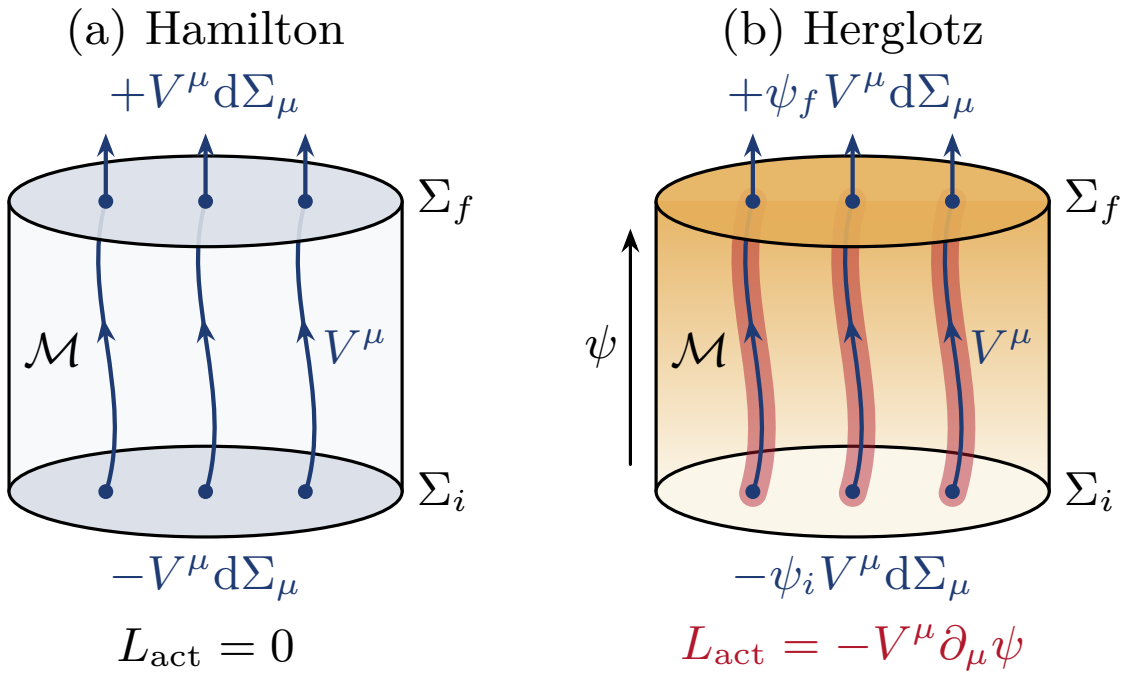
\begin{figure}[t!]
\centering
\begin{tikzpicture}[x=1cm,y=1cm,font=\small,line cap=round,line join=round]
 \def\H{1.92}
 \def\curr#1{(#1,-0.01) .. controls (#1+0.20,0.65) and (#1-0.18,1.30) .. (#1,\H)}
 \foreach \panel/\offset/\titletext in {0/0/{(a) Hamilton},1/4.28/{(b) Herglotz}}{
  \begin{scope}[xshift=\offset cm]
   \node at (0,{\H+1.12}) {\titletext};
   \ifnum\panel=0
    \def\topshade{fnavy!16}
    \def\bottomshade{fnavy!16}
    \def\initialflux{V^\mu\dd\Sigma_\mu}
    \def\finalflux{V^\mu\dd\Sigma_\mu}
    \fill[fnavy!3] (-1.30,0) rectangle (1.30,\H);
   \else
    \def\topshade{famberD!90}
    \def\bottomshade{famberL}
    \def\initialflux{\psi_i V^\mu\dd\Sigma_\mu}
    \def\finalflux{\psi_f V^\mu\dd\Sigma_\mu}
    \shade[bottom color=famberL,top color=famberD!85] (-1.30,0) rectangle (1.30,\H);
    \draw[-{Stealth[length=4.5pt]},semithick] (-1.47,0.18) -- (-1.47,{\H-0.18}) node[midway,left,inner sep=2pt] {$\psi$};
   \fi
   \draw[semithick] (-1.30,0) -- (-1.30,\H) (1.30,0) -- (1.30,\H);
   \filldraw[fill=\bottomshade,semithick] (0,0) ellipse (1.30 and 0.30);
   \foreach \x in {-0.66,0,0.66}{
    \ifnum\panel=1
     \draw[fred,line width=5.2pt,opacity=0.46] \curr{\x};
    \fi
    \draw[fnavy,thick,midarrow] \curr{\x};
    \fill[fnavy] (\x,0) circle (1.4pt);
   }
   \node at (-1.01,0.94) {$\mathcal M$};
   \node[fnavy] at (0.99,0.96) {$V^\mu$};
   \filldraw[fill=\topshade,fill opacity=.9,semithick] (0,\H) ellipse (1.30 and 0.30);
   \foreach \x in {-0.66,0,0.66}{
    \fill[fnavy] (\x,\H) circle (1.4pt);
    \draw[fnavy,thick,-{Stealth[length=4.4pt]}] (\x,\H) -- ++(0,.45);
   }
   \node[anchor=west,inner sep=2pt] at (1.32,\H) {$\Sigma_f$};
   \node[anchor=west,inner sep=2pt] at (1.32,0) {$\Sigma_i$};
   \node[fnavy,font=\small] at (0,{\H+0.70}) {$+\finalflux$};
   \node[fnavy,font=\small] at (0,-0.57) {$-\initialflux$};
   \ifnum\panel=0
    \node at (0,-1.03) {$L_{\rm act}=0$};
   \else
    \node[fred] at (0,-1.03) {$L_{\rm act}=-V^\mu\partial_\mu\psi$};
   \fi
  \end{scope}
 }
\end{tikzpicture}
\caption{Boundary term with current $V^\mu$ (blue) in the region $\mathcal M$, bounded in this example by $\Sigma_i$ and $\Sigma_f$. (a)~Hamilton's principle: the divergence of $V^\mu$ integrates to its flux through $\Sigma_i$ and $\Sigma_f$, which the surface term removes, so the interior contributes nothing. (b)~Herglotz's principle: the action is weighted by $\psi$ (shading), with $\psi_i$ and $\psi_f$ its values on the two slices. The weighted flux is again removed, but $-V^\mu\partial_\mu\psi$ [Eq.~\eqref{activationsource}, red] remains along the current and contributes to the action, which changes the field equations.}
\label{fig:mechanism}
\end{figure}

To see how $\delta\mathcal A=0$ reduces to stationarity of the final action, let $\mathcal M$ be bounded by two spacelike hypersurfaces $\Sigma_i$ and $\Sigma_f$, as in Fig.~\ref{fig:mechanism}. Orienting both surface elements towards the future, we obtain from Eqs.~\eqref{finalaction} and \eqref{actionequivalence}
\begin{equation}
 \int_{\Sigma_f}\psi s^\mu\dd\Sigma_\mu
 =\int_{\Sigma_i}\psi s^\mu\dd\Sigma_\mu+I_H[V].
 \label{twosliceaction}
\end{equation}
The initial weighted flux plays the role of $z(t_i)$ in Eq.~\eqref{mechanicalreduction}. With it held fixed, $\delta I_H[V]=0$ is equivalent to stationarity of the final weighted flux. If $\psi$ has a fixed constant value on $\Sigma_f$, the unweighted final flux is then stationary as well. If a lateral boundary is present, its weighted flux is also held fixed. The blue curves in Fig.~\ref{fig:mechanism} show the contribution of $V^\mu$ to $I_H[V]$ in Eq.~\eqref{twosliceaction}. Its flux cancels on both slices, but wherever $\psi$ changes along the current the interaction \eqref{activationsource} remains in the interior.

It is important to understand that Eqs.~\eqref{singlelaw}--\eqref{actionequivalence} hold for any local Lagrangian $L_{\rm seed}$ independent of $s^\mu$, completed by a surface term with density $\epsilon\sqrt{|h|}\,B_{\rm seed}$ in place of Eq.~\eqref{GRsurface} that leads to Eq.~\eqref{Riccisurfacevariation}. The same steps then give
\begin{equation}
 \begin{aligned}
 I_H[V]&=\vol\left(\psi L_{\rm seed}+L_{\rm act}\right)\\
 &+\surf\dd^3x\,\epsilon\sqrt{|h|}\,\psi B_{\rm seed},
 \end{aligned}
\end{equation}
where the weighted surface term must be the one required by $\psi L_{\rm seed}$ for the chosen boundary data, as Eq.~\eqref{Riccisurfacevariation} shows for the Ricci scalar. The activated interaction \eqref{activationsource} depends only on the current and the weight. One can therefore take as a starting point any modified theory of gravity and generate further theories, possibly with additional degrees of freedom. Consider, for instance, metric $f(R)$ gravity, which already propagates a scalar degree of freedom \cite{Sotiriou:2008rp,DeFelice:2010aj}. Taking $2\kappa L_{\rm seed}=f(R)$ and $2\kappa V^\mu=Z_0\nabla^\mu\psi$ gives the bulk Lagrangian
\begin{equation}
 \frac{1}{2\kappa}\left[\psi f(R)-Z_0(\nabla\psi)^2\right].
\end{equation}
For $f''\neq0$, a Legendre transformation in $R$ introduces the scalar $\Phi=\psi f'(R)$, while the weight retains its own kinetic term. The dissipation thus supplies a second scalar degree of freedom. In this work, we take $L_{\rm seed}=L_{\rm GR}$ because we ask which theories follow from GR itself.

Before obtaining the field equations from Eq.~\eqref{master}, it is worth understanding which boundary term would leave the Herglotz action unchanged, in other words, the Hamiltonian equivalent. Keeping the same surface integral as in Eq.~\eqref{singlelaw}, if one replaces the ordinary divergence in the bulk by the twisted divergence
\begin{equation}
 \frac1\psi\nabla_\mu(\psi V^\mu)
 =\nabla_\mu V^\mu-\lambda_\mu V^\mu,\label{twisteddivergence}
\end{equation}
the weight now turns the whole expression into a divergence, and we recover the cancellation of Eq.~\eqref{conservative},
\begin{equation}
 \Delta I_H=\vol\nabla_\mu(\psi V^\mu)
 -\surf\psi V^\mu\dd\Sigma_\mu\equiv0 .
\end{equation}
The ordinary divergence differs from the twisted one by $\lambda_\mu V^\mu$. Multiplication by $\psi$ gives precisely Eq.~\eqref{activationsource}, which explains the restricted equivalence of Herglotz Lagrangians \cite{Paiva:2021kuk,deLeon:2022svf,Sloan:2024kzb}. For a prescribed unit weight they coincide and $I_H[V]=I_{\rm GR}$ for every representative. Furthermore, the mechanism is already visible in classical mechanics. Adding a total derivative $\dd F(q)/\dd t$ to the Lagrangian of a particle leaves its Euler--Lagrange equations unchanged. With the damping $L_z=-\gamma$ introduced above, whose weight is $\psi=e^{\gamma t}$, the same term produces the force $-\gamma F'(q)$. The addition that leaves the motion unchanged is now $\dot F+\gamma F$, since $e^{\gamma t}(\dot F+\gamma F)=\dd(e^{\gamma t}F)/\dd t$.

\subsection{Field equations and the field governing dissipation}\label{sec:currentresponse}\label{sec:status}

We first vary the reduced action \eqref{master} with respect to the metric, holding $\psi$ and the matter fields fixed. The current may contain the metric and its derivatives, so its variation has the general form
\begin{equation}
 \begin{aligned}
 \delta_gV^\alpha&=A^{\alpha}{}_{\mu\nu}\,\delta g^{\mu\nu}+B^{\alpha\beta}{}_{\mu\nu}\,\nabla_\beta\delta g^{\mu\nu}\\
 &+C^{\alpha\beta\gamma}{}_{\mu\nu}\,\nabla_\beta\nabla_\gamma\delta g^{\mu\nu}+\dots,
 \end{aligned}
\end{equation}
with coefficients fixed by the chosen current. In the variation of $V^\alpha\partial_\alpha\psi$ we integrate by parts until no derivative acts on $\delta g^{\mu\nu}$. Thus, varying with respect to the metric yields
\begin{equation}
 \vol\partial_\alpha\psi\,\delta_gV^\alpha=\vol(D_gV)^\dagger_{\mu\nu}[\partial\psi]\,\delta g^{\mu\nu},\\
\end{equation}
where
\begin{align}
 (D_gV)^\dagger_{\mu\nu}[\partial\psi]&\equiv A^{\alpha}_{\mu\nu}\partial_\alpha\psi-\nabla_\beta\left(B^{\alpha\beta}_{\mu\nu}\partial_\alpha\psi\right)\nonumber\\
 &+\nabla_\gamma\nabla_\beta\big(C^{\alpha\beta\gamma}{}_{\mu\nu}\partial_\alpha\psi\big)-\dots
\end{align}
Adding the variation of $\sqrt{-g}$, we find that the activated term $L_{\rm act}$ has the stress tensor
\begin{equation}
 T^{(V)}_{\mu\nu}=2(D_gV)^\dagger_{\mu\nu}[\partial\psi]-g_{\mu\nu}V^\alpha\partial_\alpha\psi.\label{boundarymetricresponse}
\end{equation}
For example, the flux $2\kappa V^\mu=Z(\psi)\nabla^\mu\psi$ contains no metric derivatives, so that $(D_gV)^\dagger_{\mu\nu}[\partial\psi]=Z\,\partial_\mu\psi\,\partial_\nu\psi/(2\kappa)$, and Eq.~\eqref{boundarymetricresponse} is the usual stress tensor of a scalar field. The rest of the metric variation is straight forward and combining all contributions yields the metric field equation
\begin{equation}
 \psi(G_{\mu\nu}+\Lambda g_{\mu\nu})+(g_{\mu\nu}\Box-\nabla_\mu\nabla_\nu)\psi=\kappa\big(T^{[\psi]}_{\mu\nu}+T^{(V)}_{\mu\nu}\big),\label{fullcommonmetric}
\end{equation}
where $G_{\mu\nu}$ is the Einstein tensor, $\Box=\nabla_\mu\nabla^\mu$ and $T^{[\psi]}_{\mu\nu}$ is the stress tensor of the weighted matter action. With the matter weight held fixed in the metric variation we define
\begin{equation}
 \begin{aligned}
 I_m[\psi]&\equiv\vol\psi L_m,\\
 T^{[\psi]}_{\mu\nu}&\equiv-\frac{2}{\sqrt{-g}}\frac{\delta I_m[\psi]}{\delta g^{\mu\nu}} .
 \end{aligned}\label{weightedmatter}
\end{equation}
For matter without metric derivatives $T^{[\psi]}_{\mu\nu}=\psi T_{\mu\nu}$. The left-hand side of Eq.~\eqref{fullcommonmetric} is the nonminimal Ricci coupling of scalar--tensor gravity. 

The weight $\psi$ is usually prescribed, as in Refs.~\cite{Lazo:2017udy,Paiva:2021kuk}, however, in this work, we will consider it as a fundamental field varied together with the other fields, in which case the dissipation is determined by the dynamics. We fix $\psi$ on $\partial\mathcal M$ and vary it freely in the interior. Integrating $-V^\mu\partial_\mu\delta\psi$ by parts gives $(\nabla_\mu V^\mu)\delta\psi$ in the interior. The flux of $-V^\mu\delta\psi$ and the term $K\,\delta\psi$ from $S_{\rm GR}[\psi]$ both vanish by the Dirichlet condition. With $D_\psi V^\mu$ the linear variation of the current with respect to $\psi$, Eq.~\eqref{master} gives
\begin{equation}
L_{\rm GR}+\nabla_\mu V^\mu-(D_\psi V)^\dagger[\partial\psi]=0.\label{Ephi}
\end{equation}
If $V^\mu$ is independent of $\psi$, varying the weight imposes $L_{\rm GR}+\nabla_\mu V^\mu=0$. Otherwise the last term in Eq.~\eqref{Ephi} can supply the weight with a kinetic term.

Interestingly, even when the weight is prescribed, its equation of motion can follow from the metric and matter equations. Let $\psi=\bar\psi(x)$ be the only prescribed field in the interior, and include any additional varied scalars among the $\zeta^A$. Holding $\bar\psi$ fixed gives
\begin{equation}
 \delta I_H=\vol\big(E_{\mu\nu}\delta g^{\mu\nu}
 +E_A\delta\zeta^A\big),
\end{equation}
where $E_{\mu\nu}$ and $E_A$ are the Euler--Lagrange derivatives of $I_H$ with respect to $g^{\mu\nu}$ and $\zeta^A$, respectively, per unit invariant volume. The field equations of the metric are thus $E_{\mu\nu}=0$, and those of the matter fields, which we call the matter equations, are $E_A=0$. Consider now the variations of these fields induced by an infinitesimal diffeomorphism generated by $\xi^\mu$ of compact support in the interior, keeping $\bar\psi$ fixed. Since the prescribed weight transforms as a scalar under a change of coordinates, general covariance implies that the change of the action under these variations is
\begin{equation}
 \delta_\xi I_H=-\vol E_\psi\,\xi^\nu\partial_\nu\bar\psi,
\end{equation}
where $E_\psi$ is the left-hand side of Eq.~\eqref{Ephi} evaluated at $\bar\psi$, without imposing $E_\psi=0$ \cite{Bluhm:2014oua,Bluhm:2016dzm}. Using $\delta_\xi g^{\mu\nu}=-2\nabla^{(\mu}\xi^{\nu)}$ and integrating by parts, we obtain the identity
\begin{equation}
 2\nabla^\mu E_{\mu\nu}+E_\psi\partial_\nu\bar\psi
 +\mathcal N_\nu(E_A)\equiv0,\label{noether}
\end{equation}
where $\mathcal N_\nu(E_A)$ is the coefficient of $\xi^\nu$ obtained by integrating the matter term $E_A\delta_\xi\zeta^A$ by parts. Since every term of $\mathcal N_\nu$ contains $E_A$ or its derivatives, it vanishes when the matter equations $E_A=0$ hold. A related divergence identity was obtained in the Herglotz formulation of Brans--Dicke gravity in~\cite{Wazny:2026spa}.

Imposing $E_{\mu\nu}=0$ and $E_A=0$ therefore gives
\begin{equation}
 E_\psi\partial_\nu\bar\psi=0.
\end{equation}
Wherever $\dd\bar\psi\neq0$, the prescribed weight must thus satisfy precisely the same dynamical equation \eqref{Ephi} obtained by varying it independently. Prescribing a compatible profile then amounts locally to a choice of coordinates rather than to the removal of a degree of freedom. For a constant profile the identity imposes no such condition. A prescribed unit weight gives Einstein dynamics, whereas a constant varied weight must also satisfy $E_\psi=0$. We therefore vary the weight, treating it as a fundamental field as it is done with the metric. 

\section{Multiple laws}\label{sec:independentlaws}

A single law does two things at once: its scalar multiplies the Einstein--Hilbert and matter densities, and it activates the boundary term. But there is no reason for each contribution to have the same law. In fact there are three reasons to let different contributions to the action obey different laws, that is, to carry different weights.

The first is observational. If the matter Lagrangian carries a weight $\psi_m(\chi)$, the scalar $\chi$ couples directly to matter. To see how this affects the conservation of energy--momentum, consider the action $I_m[\psi_m]$ of Eq.~\eqref{weightedmatter}, with $L_m$ independent of $\chi$.
Since the matter action is itself diffeomorphism invariant, the identity \eqref{noether} applies to it separately. Its bulk Euler--Lagrange derivatives with respect to the inverse metric and the scalar are $-T^{[\psi_m]}_{\mu\nu}/2$ and $\psi_m'L_m$, respectively, with $\psi_m'=\dd\psi_m/\dd\chi$. Imposing the matter equations, so that $\mathcal N_\nu(E_A)=0$, the identity reduces to
\begin{equation}
 -\nabla^\mu T^{[\psi_m]}_{\mu\nu}
 +\psi_m'L_m\partial_\nu\chi=0.
\end{equation}
Using $\partial_\nu\psi_m=\psi_m'\partial_\nu\chi$ and $\lambda^{(m)}_\nu=-\partial_\nu\ln\psi_m$, we thus obtain
\begin{equation}
 \nabla^\mu T^{[\psi_m]}_{\mu\nu}
 =L_m\partial_\nu\psi_m
 =-\psi_m L_m\lambda^{(m)}_\nu .
\end{equation}
The exchange of energy-momentum between matter and the scalar is thus along the Herglotz covector $\lambda^{(m)}_\nu$. For electromagnetism, with field strength $F_{\mu\nu}$, the factor $\psi_m$ in $-\psi_m F_{\mu\nu}F^{\mu\nu}/4$ cannot be absorbed into a conformal change of metric. At fixed bare charge the fine-structure constant varies as $\alpha\propto\psi_m^{-1}$, so that $\partial_\nu\ln\alpha=\lambda^{(m)}_\nu$. Bounds on fifth forces and on the variation of couplings therefore strongly constrain the matter weight \cite{Will:2014kxa}. Keeping matter minimally coupled while allowing gravity to dissipate already requires two laws, with unit weight for matter and a nontrivial weight for gravity.

The second reason is the structure of effective actions. The Einstein--Hilbert term, the vacuum energy, the topological densities and the matter Lagrangian have different physical origins, and in an effective action each of them carries its own coupling. The local renormalization group promotes these couplings to independent spacetime-dependent sources, whose gradients generate interactions of the same form as the activated terms found here \cite{Osborn:1991gm}.

Finally, the third reason is related to the different expressions of the weights. If the weight is tied to a local change of scale, as in the reduction of GR by dynamical similarity \cite{Sloan:2024kzb,mm8c-93v9}, each contribution acquires the power of the weight set by its scaling dimension. For $\widehat g_{\mu\nu}=\psi g_{\mu\nu}$ in four dimensions,
\begin{align}
 \sqrt{-\widehat g}\,\widehat R&=\psi\sqrt{-g}\,\big[R-3\Box\ln\psi-\tfrac32(\nabla\ln\psi)^2\big],\nonumber\\
 \sqrt{-\widehat g}\,\Lambda&=\psi^2\sqrt{-g}\,\Lambda,\quad
 \sqrt{-\widehat g}\,\widehat{\GB}=\sqrt{-g}\,\big(\GB+\nabla_\mu J^\mu\big),\label{scalingweights}
\end{align}
where $\GB$ is the Gauss--Bonnet (Euler) density and $J^\mu$ the current generated by the conformal change $\psi=e^{-2\chi}$. The Ricci, vacuum and Euler densities thus carry the weights $\psi$, $\psi^2$ and $1$, and the remaining derivative terms have the forms of the scalar flux, of its activation and of the conformal Euler current.

These considerations motivate the laws considered below; their choice remains part of the physical input, like the choice of currents.

We decompose the Einstein--matter density into contributions labelled by $I$, $L_{\rm GR}=\sum_IL_I$. A contribution may be the Einstein--Hilbert, vacuum or matter density, or a pure boundary term with $L_I=0$. Each has its own action current $s_I^\mu$ and weight $\psi_I$. Denoting the Ricci contribution by $R$ and writing $\lambda_{I,\mu}\equiv\lambda^{(I)}_\mu=-\partial_\mu\ln\psi_I$, we obtain from Eq.~\eqref{singlelaw}
\begin{equation}
 \begin{aligned}
 \nabla_\mu s_I^\mu&=L_I+\nabla_\mu V_I^\mu+\lambda_{I,\mu}s_I^\mu+\epsilon\left(\delta_{IR}\frac{K}{\kappa}-n_\mu V_I^\mu\right)
 \delta_{\partial\mathcal M} .
 \end{aligned}\label{commonaccumulationlaw}
\end{equation}
The Kronecker delta $\delta_{IR}$ assigns the York--Gibbons--Hawking term to the same law as the Ricci scalar. Each divergence carries its own cancelling surface integral.

Several action currents do not mean several actions. The quantity made stationary is given by
\begin{equation}
 \mathcal A=\sum_I\surf\psi_I s_I^\mu\dd\Sigma_\mu.\label{objective}
\end{equation}
The weights must appear in this sum because, as noted after Eq.~\eqref{weightedlaw}, each Herglotz equation determines $s_I^\mu$ only up to shifts $u_I^\mu$ with $\nabla_\mu(\psi_I u_I^\mu)=0$, which leave the flux of $\psi_I s_I^\mu$ unchanged but not, in general, that of $s_I^\mu$. The sum is made stationary, rather than each flux separately, because the contributions share the metric. A constant rescaling of a single $\psi_I$ leaves its Herglotz equation unchanged but not Eq.~\eqref{objective}, so the relative normalization of the weights is part of the definition of the theory. Moreover, the York--Gibbons--Hawking term enters this action only once, with the Ricci weight $\psi_R$,
\begin{equation}
 \sum_I\vol\psi_I\,\epsilon\,\delta_{IR}\frac{K}{\kappa}\,
 \delta_{\partial\mathcal M}=S_{\rm GR}[\psi_R].\label{sectorsurface}
\end{equation}

Hamilton's principle works in the same way, but there the split cannot be noticed. Without feedback the accumulation of action is linear (the invariant volume element is understood),
\begin{equation}
 \int_{\mathcal M}(L_1+L_2)=\int_{\mathcal M}L_1+\int_{\mathcal M}L_2,
\end{equation}
so that one total or several totals give the same number. Under Herglotz's principle each total feeds back on itself through the term $\lambda_{I,\mu}s_I^\mu$ of its Herglotz equation. Adding all contributions to one total then gives a different action from adding each contribution to its own total whenever their weights differ. With a common weight, including its normalization, the two bookkeepings coincide.

In mechanics each contribution accumulates its own action $z_I$ by $\dot z_I=L_I-\gamma_Iz_I$, which integrates as in Eq.~\eqref{mechanicalreduction} with its own transfer factor $\mathcal D_I(t,t_f)=e^{-\gamma_I(t_f-t)}$. With the normalization $\psi_I(t_f)=1$ for every $I$, the mechanical counterpart of Eq.~\eqref{objective} differs from $\sum_I z_I(t_f)$ only by a fixed initial term. Summing over the contributions gives
\begin{equation}
 \sum_Iz_I(t_f)=\sum_I\mathcal D_I(t_i,t_f)\,z_I(t_i)+\int_{t_i}^{t_f}\sum_I\mathcal D_I(t,t_f)\,L_I\,\dd t.\label{mechanicalsum}
\end{equation}
The first term is fixed by the initial data, so the stationarity of the total final action is the stationarity of the ordinary mechanical action
\begin{equation}
 I=\int_{t_i}^{t_f}\sum_I\mathcal D_I(t,t_f)\,L_I\,\dd t,\label{mechanicalaction}
\end{equation}
whose Euler--Lagrange equations are the equations of motion. Two uncoupled oscillators, with Lagrangian $L_a+L_b$, show what this means physically. A single law with damping rate $\gamma$ damps both, because the Herglotz equation adds the same friction term to the equation of every momentum. With two laws, one with rate $\gamma$ for $L_a$ and one with vanishing rate for $L_b$, the functional \eqref{mechanicalaction} becomes
\begin{equation}
 I=\int_{t_i}^{t_f}\big(e^{-\gamma(t_f-t)}L_a+L_b\big)\dd t,\label{twooscillators}
\end{equation}
so that only the first oscillator is damped, while the second keeps its energy. With a prescribed weight the partner of the exchange is an unresolved sink; with a varied weight it is the weight itself, which then belongs to the description, as the auxiliary oscillator does in the treatment of damping of Ref.~\cite{Bateman1931}.

In field theory we multiply each Herglotz equation by its own weight $\psi_I$ and integrate. Summing over the contributions and using Eq.~\eqref{sectorsurface} gives
\begin{align}
 \mathcal A&=\vol\sum_I\psi_I\big(L_I+\nabla_\mu V_I^\mu\big)\nonumber\\
 &+S_{\rm GR}[\psi_R]-\sum_I\surf\psi_I V_I^\mu\dd\Sigma_\mu .\label{summedbalance}
\end{align}
Applying Eq.~\eqref{sectorbalance} to each divergence, we obtain the reduced action
\begin{equation}
 I_H=\vol\sum_I\big(\psi_IL_I-V_I^\mu\partial_\mu\psi_I\big)+S_{\rm GR}[\psi_R].\label{multiple}
\end{equation}
As in Eq.~\eqref{actionequivalence}, $\mathcal A=I_H$ and $\delta\mathcal A=\delta I_H$ on the Herglotz constraints. The fields shared by several contributions are varied only once. With two slices and no lateral flux it suffices to fix the sum of the weighted initial fluxes.

If the Ricci density and the divergence carry different weights $F=\psi_R$ and $\psi_D$, the Ricci sector is $I_R[F]+S_{\rm GR}[F]$ and the boundary term gives $-V^\mu\partial_\mu\psi_D$. In particular, when dissipation is confined to the divergence, $F=1$ and the usual York--Gibbons--Hawking term is retained. With the twisted divergence \eqref{twisteddivergence} the cancellation is complete for each law separately.

Even with unit weight for matter, a varying Ricci weight couples the scalar to matter through the metric. The Cassini measurement of the post-Newtonian parameter $\gamma$ \cite{Bertotti2003} then requires the scalar to be massive, screened or weakly coupled. For a massless Brans--Dicke scalar it gives $\omega\gtrsim4\times10^4$ \cite{Will:2014kxa}. If the vacuum density shares the Ricci weight $F$, its contribution to the potential is $F\Lambda/\kappa$ in the Jordan frame and $\Lambda/(\kappa F)$ in the Einstein frame. For constant Brans--Dicke parameter the latter is an exponential of the canonical scalar. To retain a cosmological constant in the frame in which matter is minimally coupled, we give the vacuum density unit weight, in other words $\psi_\Lambda=1$.

A contribution with unit weight obeys Hamilton's principle, and if all the weights are unity Eq.~\eqref{multiple} reduces to $I_{\rm GR}$. Several laws need not mean several fields, since their weights may be different functions of one scalar. Conversely, independent weights lead to multi-field theories. With $n$ scalars $\phi^a$, the construction of Sec.~\ref{sec:scalar} gives tensor--multi-scalar gravity, $(2\kappa)^{-1}\big[F(\phi)R-C_{ab}(\phi)\nabla_\mu\phi^a\nabla^\mu\phi^b-2U(\phi)\big]$ with a field-space metric $C_{ab}$ set by the weights and the currents \cite{Damour:1992we,Kaiser:2010ps,Kuusk:2015dda}, and all $n$ scalars can have positive kinetic energy only if enough independent weights distinguish them, Eq.~\eqref{lawrankbound}. The laws label contributions to the action rather than components of a single action current, so the construction extends the single-current problem and is not a consequence of the multicontact formalism, which assigns one dissipation form to each Lagrangian \cite{deLeon:2022hdv,deLeon:2024ztn,ExtendedMulticontact2026}. Herglotz principles with several action variables have also been formulated in mechanics. In the generalized principle of Ref.~\cite{Leok:2026igt} the action variables share one Lagrangian, and the equations of motion depend on them only through the sum of its derivatives with respect to them, so that separate rates for separate contributions are not represented. In the multi-objective principle of Ref.~\cite{cheng2021multiobject} each action variable has its own Lagrangian, the variables are coupled linearly, and each final value is extremized separately. Here each contribution has its own density and its own Herglotz equation, the action currents are not coupled to one another, and a single objective, the sum \eqref{objective}, is extremized.

For weights that are fixed functions of $n$ varied scalars $\phi^a$, the Dirichlet data are those of the scalars. Writing $\psi_{I,a}=\partial\psi_I/\partial\phi^a$, we see that $\delta\phi^a=0$ on $\partial\mathcal M$ implies $\delta\psi_I=\psi_{I,a}\delta\phi^a=0$ for every law. The converse holds at a point if and only if the matrix $\psi_{I,a}$ has rank $n$ there. The scalar equations are
\begin{equation}
 E_a=\sum_I\Big[\psi_{I,a}\big(L_I+\nabla_\mu V_I^\mu\big)-(D_aV_I)^\dagger[\partial\psi_I]\Big]=0,\label{correlatedscalar}
\end{equation}
one for each scalar rather than one for each Herglotz equation, where $D_aV_I$ denotes the linear variation of the whole current with respect to $\phi^a$.

In the same way as for a single law, Eq.~\eqref{noether}, the weights of several laws can be either prescribed or treated as fundamental fields, varied together with the metric. For weights that are functions of the scalars $\phi^a$, and an interior action free of reference structure, as in the curvature formulation of Sec.~\ref{sec:formulations}, the identity \eqref{noether} becomes
\begin{equation}
 2\nabla^\mu E_{\mu\nu}+\sum_aE_a\,\partial_\nu\phi^a+\mathcal N_\nu(E_A)\equiv0,\label{multinoether}
\end{equation}
and it holds in both cases. For a single prescribed weight, the metric and matter equations were enough to recover its dynamical equation wherever its gradient is nonzero. For several prescribed scalars $\bar\phi^a(x)$ they give only the combination $\sum_aE_a\partial_\nu\bar\phi^a=0$ \cite{Bluhm:2014oua,Bluhm:2016dzm}. If the gradients of the scalars are linearly independent, every scalar equation still follows, and the prescribed scalars are locally the varied ones used as coordinates, which extends to several laws the result known for one external scalar in Brans--Dicke gravity \cite{Chauvineau:2015cha}. If they are linearly dependent, as is always the case for more than four scalars, some of the scalar equations are lost and the prescribed weights act as background structures. This argument assumes that matter obeys the equations of the same weighted action, which is not required in the earlier Herglotz formulations of gravity with a prescribed covector \cite{Lazo:2017udy,Paiva:2021kuk,Wazny:2026ywx}. As for the single law, we therefore treat the scalars as fundamental fields, unless stated otherwise. Moreover, with one weight the whole action dissipates at the same rate, but with several laws each contribution has its own rate, and since the weights are functions of the scalars, it is given by
\begin{equation}
 \lambda_{I,\mu}=-\sum_a\frac{\partial\ln\psi_I}{\partial\phi^a}\,\partial_\mu\phi^a .\label{correlatedcovectors}
\end{equation}
Because the scalars are fundamental fields, these rates are not chosen by hand but determined by the field equations, and they are related to one another, since they depend on the same scalars. If a single scalar controls all the weights, the ratio of any two rates depends only on the value of that scalar. Moreover, the scalar equation \eqref{correlatedscalar} contains the sum over all the laws, so the source of one law can change the weight of another.

The simplest assignment keeps the Einstein--matter density conservative and subjects only the boundary term to Herglotz's principle. Denoting the reduced action for this assignment by $I_H^\partial$, we obtain from Eq.~\eqref{multiple}
\begin{equation}
 I_H^\partial=I_{\rm GR}-\vol V^\mu\partial_\mu\psi,\label{boundaryonly}
\end{equation}
and the Einstein equations acquire only the stress tensor \eqref{boundarymetricresponse}. Unless stated otherwise, matter will obey Hamilton's principle and the currents will be independent of matter, so that matter is minimally coupled and conserved.

Consider the simple example $2\kappa V^\mu=Z_0\nabla^\mu\psi$ with constant $Z_0>0$. Its Herglotz equation has the ordinary source $Z_0\Box\psi/(2\kappa)$, and the kinetic term needs no additional surface action for Dirichlet data. Equation~\eqref{boundaryonly} becomes
\begin{equation}
 I_H^\partial=I_{\rm GR}-\frac{Z_0}{2\kappa}\vol(\nabla\psi)^2.\label{conservativegradient}
\end{equation}
The scalar equation is $\Box\psi=0$. The two appearances of $\psi$, as the weight and in the current, contribute equally to it; for this flux either alone would give the same equation with half the coefficient, but in general they contribute different terms, and both must be varied, as in Eq.~\eqref{Ephi}. A prescribed profile with nonvanishing gradient gives the same theory: by Eq.~\eqref{multinoether} it must obey $\Box\bar\psi=0$, and prescribing it amounts to choosing $\bar\psi$ as a harmonic coordinate. The theory is GR minimally coupled to a massless scalar with positive kinetic energy. A field that was pure gauge under Hamilton's principle now propagates, while the Einstein--Hilbert and matter densities remain untouched. 

Furthermore, it matters which contribution carries which current. Transferring a compactly supported vector $C^\mu$ from the current of contribution $J$ to that of contribution $I$ leaves the total current, the ordinary action and every conservative quantity unchanged, yet Eq.~\eqref{multiple} changes by
\begin{equation}
 \Delta I_C=-\vol C^\mu\partial_\mu(\psi_I-\psi_J).\label{relativecurrentlaw}
\end{equation}
This vanishes for every such transfer only if the two weights differ by a constant, and invariance under transfers of ordinary densities as well requires equal weights. As an example, take two contributions without ordinary densities and opposite currents $\pm C^\mu$, with $2\kappa C^\mu=-Z(\psi)\nabla^\mu\psi$ and $Z>0$. The total current vanishes, and with unit weights the theory is GR. If the contribution that carries $+C^\mu$ keeps unit weight while the one that carries $-C^\mu$ carries a varied weight $\psi$, Eq.~\eqref{relativecurrentlaw} gives the kinetic term $-Z(\psi)(\nabla\psi)^2/(2\kappa)$, and a scalar propagates; the opposite assignment gives a ghost. A vanishing total current can produce an additional physical degree of freedom, and neither the complete Einstein action nor the total current reveals which prescription has been chosen.

One may ask whether distinct laws merely express a single law in a complicated way. The total action current $s^\mu=\sum_Is_I^\mu$ has the bulk source $L_{\rm GR}+\nabla_\mu\sum_IV_I^\mu+\sum_I\lambda_{I,\mu}s_I^\mu$. A closed linear Herglotz equation for this current, with the same source and valid for arbitrary compatible current data, exists if and only if
\begin{equation}
 \lambda_{I,\mu}=\lambda_\mu\quad\text{for all }I.\label{universallawcriterion}
\end{equation}
The divergence equations constrain the derivatives of the individual currents but not their values at a point, and opposite shifts of two individual currents leave $s^\mu$ unchanged while changing the last term by an amount proportional to $\lambda_I-\lambda_J$. On a connected region the criterion requires proportional weights, but a single weight multiplying the total current in Eq.~\eqref{objective} requires equal weights. Different normalizations still distinguish the contributions and, by Eq.~\eqref{relativecurrentlaw}, do not in general restore invariance under redistribution. Multiple laws therefore extend the single-law theory.

\section{The nature of the boundary terms}\label{sec:origin}\label{sec:formulations}

With the boundary terms being central to the previous results, a natural question emerges: are the boundary terms an arbitrary addition, or part of the theory? The action of GR is fixed only up to such terms, and nothing in the conservative theory selects one representative. A dissipative principle must therefore specify which representative it weights, so the boundary term is part of the definition of a dissipative theory, not an addition to it. Physically, a boundary term redistributes the action between the interior of a region and its boundary without changing the total. A principle that adds up the action uniformly cannot see such a redistribution, whereas one that weights the action along the history turns it into an interaction. We now consider the origins of these terms in GR, namely its different formulations, its conformal frames, its topological sector and its quantum corrections, and close with the property that unifies the two principles: a boundary term may depend on the weight itself.

\subsection{Formulations of general relativity}

The first and most important origin is the multiplicity of formulations of GR. The Einstein--Hilbert density contains second derivatives of the metric, which is why the York--Gibbons--Hawking term is needed, and the other formulations of GR move second derivatives into a divergence. The $\Gamma\Gamma$ density, quadratic in the Christoffel symbols, retains only first derivatives of the metric \cite{LandauLifshitz}; written covariantly with a flat background connection, it is the nonmetricity scalar of symmetric teleparallel gravity \cite{Katz:1996nr,BeltranJimenez:2017tkd,BeltranJimenez:2019esp}. The ADM formulation removes the second time derivatives to obtain a Hamiltonian \cite{Arnowitt:1962hi,Poisson:2009pwt}, and the teleparallel equivalent of GR (TEGR) replaces the curvature of the Levi-Civita connection by the torsion of a flat connection \cite{Aldrovandi:2013wha,Bahamonde:2015zma}. Each of these steps costs a divergence, and Table~\ref{tab:formulations} lists the resulting representatives; the identities are collected in App.~\ref{app:formulations}. In every case the current depends on a reference structure: the coordinates for Einstein's $\Gamma\Gamma$ density, the flat connection for its symmetric teleparallel form, the tetrad frame for TEGR, and the foliation for the canonical density. That these structures are absent from the field equations of GR is the content of Eq.~\eqref{conservative}.

\begin{table*}[t]
\caption{Formulations of GR as representatives $I_0[V_X]$ of the complete Einstein action (App.~\ref{app:formulations}). Each bulk density is $L_X=L_{\rm GR}+\nabla_\mu V_X^\mu$, with the matter Lagrangian common to all. Here $Q$ and $T$ are the nonmetricity and torsion scalars, ${}^{(3)}\!R$ is the scalar curvature of the slices and $K_{ij}$ their extrinsic curvature. The vector $w^\mu$ is the $\Gamma\Gamma$ current of Eq.~\eqref{GammaGamma}, $Q^\mu-\tilde Q^\mu=-w^\mu$ the symmetric teleparallel boundary vector built from the two traces of the nonmetricity, $T^\mu$ the torsion vector, and $a^\mu$, $K$ the acceleration and expansion of the unit normal $n^\mu$ of the slicing.}\label{tab:formulations}
\small
\setlength{\tabcolsep}{4pt}
\renewcommand{\arraystretch}{1.4}
\begin{ruledtabular}
\begin{tabular}{p{0.2\textwidth}p{0.22\textwidth}p{0.15\textwidth}p{0.15\textwidth}p{0.18\textwidth}}
Formulation & $2\kappa(L_X-L_m)$ & $2\kappa V_X^\mu$ & Reference structure & $2\kappa L_{\rm act}$ \\
\hline
Einstein--Hilbert (curvature) & $R-2\Lambda$ & $0$ & none & $0$ \\
Einstein $\Gamma\Gamma$, symmetric teleparallel & $Q-2\Lambda$ & $-w^\mu$ & flat torsion-free connection & $w^\mu\partial_\mu\psi$ \\
Teleparallel (TEGR) & $-T-2\Lambda$ & $-2T^\mu$ & tetrad frame & $2T^\mu\partial_\mu\psi$ \\
Canonical (ADM) & ${}^{(3)}\!R+K_{ij}K^{ij}-K^2-2\Lambda$ & $2(a^\mu-n^\mu K)$ & foliation & $2(Kn^\mu-a^\mu)\partial_\mu\psi$ \\
\end{tabular}
\end{ruledtabular}
\end{table*}

Under Herglotz's principle this equivalence is lost. By Eq.~\eqref{productrule}, the activated interaction $-V^\mu\partial_\mu\psi$ is equal to $\psi\nabla_\mu V^\mu$ together with the compensating surface term. The weight thus multiplies the very divergence that distinguishes one formulation from another, and this divergence can no longer be discarded. If it depends on the coordinates, a tetrad frame or a foliation, so do the field equations as soon as the weight varies.

The $\Gamma\Gamma$ density shows this most simply: Herglotz's principle was first applied to gravity with this density, and the resulting field equations were found to hold only in particular coordinate systems \cite{Lazo:2017udy,Paiva:2021kuk}. In coordinates in which the background connection of Eq.~\eqref{GammaGamma} vanishes, $Q$ is Einstein's density and $w^\mu=g^{\alpha\beta}\Gamma^\mu_{\alpha\beta}-g^{\mu\alpha}\Gamma^\beta_{\alpha\beta}$. Neither is covariant, because the Christoffel symbols are not tensors, and at any point $Q$ can even be made to vanish by a choice of locally inertial coordinates. Under Hamilton's principle this is harmless: $\sqrt{-g}\,Q$ differs from the scalar density $\sqrt{-g}\,R$ by the divergence of $\sqrt{-g}\,w^\mu$, which does not enter the field equations. Under Herglotz's principle, with a single weight,
\begin{equation}
 \psi\sqrt{-g}\,Q=\psi\sqrt{-g}\,R-\partial_\mu\big(\psi\sqrt{-g}\,w^\mu\big)+\sqrt{-g}\,w^\mu\partial_\mu\psi .\label{weightedGammaGamma}
\end{equation}
The divergence is cancelled by the weighted surface integral, but the last term is not. The Herglotz theory built on the $\Gamma\Gamma$ density is therefore the covariant theory built on the Einstein--Hilbert density plus the activated current $w^\mu\partial_\mu\psi$, and since $w^\mu$ is not a vector, this term, and with it the field equations, depends on the coordinates. This is the origin of the restriction to particular coordinate systems found in Ref.~\cite{Paiva:2021kuk} for the theory of Ref.~\cite{Lazo:2017udy}, and the reason why it disappears when the Einstein--Hilbert density is weighted instead. Writing the density covariantly with a background connection does not remove this dependence but transfers it to the connection, which then plays the role of preferred coordinates.

The same observation accounts for known features of teleparallel theories. With a single weight, the weighted symmetric teleparallel and teleparallel densities, $\psi Q$ and $-\psi T$, are scalar--nonmetricity and scalar--torsion theories \cite{Jarv:2018bgs,Geng:2011aj}, and the activated currents of Table~\ref{tab:formulations} are, up to a divergence, exactly the nonminimal couplings to the boundary terms $\nabla_\mu(Q^\mu-\tilde Q^\mu)$ and $2\nabla_\mu T^\mu$ that distinguish these theories from scalar--curvature gravity \cite{Bahamonde:2015hza,Bahamonde:2018miw,Runkla:2018xrv}. Here these couplings are not added to the action: they follow from the variational principle. The coupling to the teleparallel boundary term is also responsible for the dependence on the local Lorentz frame familiar from $f(T)$ gravity \cite{Ferraro:2006jd,Bengochea:2008gz,Li:2010cg,Bahamonde:2015zma,Golovnev:2017dox}. If reference independence is required, the reference structures must be introduced covariantly and varied, as in covariant $f(T)$ gravity \cite{Krssak:2015oua}, and their dynamics becomes part of the theory. To our knowledge, Herglotz's principle has so far been applied to gravity with the $\Gamma\Gamma$ density in fixed coordinates \cite{Lazo:2017udy}, with the Einstein--Hilbert density \cite{Paiva:2021kuk,Gaset:2022syg,Wazny:2026spa}, and in homogeneous, Palatini and connection variables through dynamical similarity \cite{Sloan:2022exs,mm8c-93v9,Bell:2026dmg}; dissipative formulations of teleparallel and symmetric teleparallel gravity with varied reference structures, and of the canonical formulation, remain to be developed.

A dissipative formulation of GR is therefore not determined by the conservative theory alone. Of the formulations in Table~\ref{tab:formulations}, only the curvature one, the Einstein--Hilbert density completed by the York--Gibbons--Hawking term, yields a weighted density free of reference structure, and in the rest of the paper we work with it. The same criterion tells which currents can be added to it without introducing background structure: those whose divergences are local invariants of the fields, even when the currents themselves are not. These are scalar fluxes $\nabla^\mu W(\phi)$, curvature gradients such as $\nabla^\mu R$, and the characteristic currents of the Euler and Pontryagin densities, whose divergences are fixed by the Chern--Weil theorem \cite{Deruelle:2018vtt}. The remaining origins of boundary terms supply such currents.

\subsection{Conformal frames}

The second origin is the freedom to rescale the metric. Consider two conformally related metrics $\widehat g_{\mu\nu}=\chi g_{\mu\nu}$, with $\chi>0$. From Eq.~\eqref{scalingweights} we have
\begin{equation}
 \chi\widehat R+\frac32(\nabla\ln\chi)^2
 =R-3\Box\ln\chi .
\end{equation}
Thus, writing the Einstein--Hilbert action in a different conformal frame introduces a divergence whose current is
\begin{equation}
 2\kappa V^\mu=-3\nabla^\mu\ln\chi .
\end{equation}
The York--Gibbons--Hawking term transforms accordingly \cite{Casadio:2001ff,Dyer:2008hb},
\begin{equation}
 \frac{\sqrt{|\widehat h|}}{\chi}\widehat K
 =\sqrt{|h|}\left(K+\frac32 n^\mu\nabla_\mu\ln\chi\right),
\end{equation}
where $\widehat h_{ij}$ and $\widehat K$ are the induced metric and the trace of the extrinsic curvature in the conformally related frame. The last term supplies precisely the surface integral that cancels the divergence in the bulk, as in Eq.~\eqref{conservative}. This cancellation is part of the classical equivalence of conformal frames \cite{Dicke:1961gz,Flanagan:2004bz}.

The freedom to choose a conformal frame thus supplies a boundary current built entirely from a scalar and the metric, without introducing any reference structure. Under Herglotz's principle, assigning a weight $\psi$ to this boundary term gives, by Eq.~\eqref{activationsource},
\begin{equation}
 2\kappa L_{\rm act}=3\nabla^\mu\ln\chi\,\partial_\mu\psi .
\end{equation}
Interestingly, the conformal factor and the weight need not be independent fields. When they coincide, the boundary term generated by the change of conformal frame supplies a kinetic term for the very field that governs dissipation.

\subsection{Topology and characteristic currents}

The third origin is topology. The Euler and Pontryagin densities,
\begin{align}
 \GB&=R_{\mu\nu\rho\sigma}R^{\mu\nu\rho\sigma}-4R_{\mu\nu}R^{\mu\nu}+R^2,\nonumber\\
 \mathcal P_g&=\tfrac12\epsilon^{\mu\nu\rho\sigma}R^\alpha{}_{\beta\rho\sigma}R^\beta{}_{\alpha\mu\nu},\label{EulerDensity}
\end{align}
admit local characteristic currents defined by $\nabla_\mu C_E^\mu=\GB$ and $\nabla_\mu C_P^\mu=\mathcal P_g$. Their construction requires reference data, whereas their divergences are independent of these data and the completed integrals are topological \cite{Lovelock:1971yv,Myers:1987yn,Deruelle:2018vtt,Alexander:2009tp}. Linear combinations of $\GB$, $\mathcal P_g$ and $\Box R$ with constant coefficients are the only four-derivative curvature densities whose metric Euler--Lagrange derivative vanishes identically, so they exhaust the curvature boundary terms at this order. Gauge fields contribute in the same way. With $\epsilon^{\mu\nu\rho\sigma}$ the Levi-Civita tensor, let $\tilde F^{\mu\nu}=\tfrac12\epsilon^{\mu\nu\rho\sigma}F_{\rho\sigma}$ be the dual of $F_{\mu\nu}=2\nabla_{[\mu}A_{\nu]}$. The $\theta$ density $F_{\mu\nu}\tilde F^{\mu\nu}$ of this $U(1)$ field is the divergence of the gauge-dependent current $C_\theta^\mu=\epsilon^{\mu\nu\rho\sigma}A_\nu F_{\rho\sigma}$, so a $\theta$ term with matched surface integral has no effect under Hamilton's principle, classically and to all orders in perturbation theory. For a non-Abelian field the surface integral of the Chern--Simons current changes under large gauge transformations and $\theta$ is physical nonperturbatively, and the gravitational current $C_P^\mu$ likewise depends on the frame. Under Herglotz's principle the current $V^\mu=c_\theta C_\theta^\mu$ with constant $c_\theta$ gives, by Eq.~\eqref{productrule}, the gauge-invariant interaction $c_\theta\,\psi F_{\mu\nu}\tilde F^{\mu\nu}$. For a constant scale $f>0$ and $\psi=1+\chi/f$, positive for $\chi>-f$, the activated term is exactly $-(c_\theta/f)\,C_\theta^\mu\partial_\mu\chi$, which equals the axion--photon coupling $(c_\theta/f)\,\chi F_{\mu\nu}\tilde F^{\mu\nu}$ of axion electrodynamics up to a divergence with matched flux \cite{Peccei:1977hh,Weinberg:1977ma,Wilczek:1977pj,Wilczek:1987mv}; an exponential weight $e^{\chi/f}$ gives the same coupling at leading order in $\chi/f$. The Chern--Simons current of a non-Abelian field gives the axion--gluon coupling in the same way.

\subsection{Quantum corrections}

The fourth origin is quantum: fields on curved backgrounds generate total derivatives. For a scalar whose mass depends on a background field $\chi$, the heat-kernel coefficient that governs the logarithmic divergence of the one-loop effective action contains the total derivatives $\Box R$ and $\Box m^2(\chi)$ \cite{Vassilevich:2003xt,Birrell:1982ix,Parker:2009uva,Barvinsky:1994cg}, the Euler and Pontryagin densities appear in the trace and gravitational axial anomalies \cite{Deser:1993yx,Duff:1993wm,Alvarez-Gaume:1983ihn}, and Euler couplings of a scalar arise in dilaton anomaly matching and in string effective actions \cite{Komargodski:2011vj,Zwiebach:1985uq,Kanti:1995vq}. The boundary coefficients that accompany these bulk terms depend on the quantum boundary conditions and need not cancel them \cite{McAvity:1992fq,Barvinsky:1995dp,Jacobson:2013yqa,Fursaev:2015wpa,Solodukhin:2015eca}. A boundary term is identically zero in the ordinary action and therefore cannot affect the conventional path integral with the same measure and boundary data: quantum field theory singles out the operators, not their coefficients, and Herglotz's principle provides one way for them to acquire dynamical meaning.

\subsection{The boundary current and the weight}

Whatever their origin, the activation of these terms is robust. The bulk equations are insensitive to improvements $V^\mu\to V^\mu+W^\mu$ with $W^\mu=\nabla_\nu U^{\mu\nu}$ and $U^{\mu\nu}=-U^{\nu\mu}$. Since $\nabla_\mu W^\mu=0$, the action changes by $-\surf\psi W^\mu\dd\Sigma_\mu$ unless this weighted flux vanishes or is compensated. A constant rescaling of the weight leaves the covector unchanged but rescales $L_{\rm act}$ for a fixed current. With several laws the relative normalizations therefore enter the action \eqref{objective}.

Furthermore, the identity \eqref{conservative} holds whatever the arguments of the current, including the weight, so nothing in GR prevents a boundary term from depending on it. For a family of weights $\psi_\alpha=e^{\alpha w(\chi)}$, with fixed $w$ and constant $\alpha$, the weight is unity for every history at $\alpha=0$, the principle is Hamilton's, and $\chi$ is redundant for any current; at $\alpha\neq0$ the boundary term yields $-\alpha e^{\alpha w}V^\mu\partial_\mu w$. One space of trial histories thus contains both prescriptions, and the scalar needed by the dissipative ones is invisible to Hamilton's principle because the whole boundary term vanishes. If the weight is the only additional field, the leading current is a function of the weight times its gradient. Requiring it to be invariant under the constant rescalings of $\psi$, which leave the covector $\lambda_\mu$ unchanged, fixes it up to a constant,
\begin{equation}
 2\kappa V^\mu=\omega_0\nabla^\mu\ln\psi=-\omega_0\lambda^\mu.\label{conformalcurrent}
\end{equation}
This is the conformal boundary term with the weight as conformal factor and an arbitrary coefficient. The conformal frame itself corresponds to $\omega_0=-3$, for which the scalar is a ghost when the Ricci density shares the weight (Sec.~\ref{sec:scalar}). In that case the scalar kinetic form degenerates at $\omega_0=-3/2$. Weyl invariance also requires a potential proportional to $\psi^2$ (including zero) and Weyl-invariant matter if present. Its activation gives
\begin{equation}
 2\kappa L_{\rm act}=-\omega_0\,\psi\,\lambda_\mu\lambda^\mu=-\frac{\omega_0}{\psi}(\nabla\psi)^2.\label{selfactivation}
\end{equation}
The current built from the weight is thus activated into the square of the Herglotz covector: the rate of dissipation becomes the kinetic energy of the field that governs it, which is positive for $\omega_0>0$. When the Ricci density shares this weight, the theory is Brans--Dicke gravity (Sec.~\ref{sec:scalar}). More generally, a scalar flux $2\kappa V^\mu=\nabla^\mu W(\chi)$ activates into $-W'(\chi)\,\partial_\mu\chi\,\partial^\mu\psi/(2\kappa)$, a kinetic term if the weight is a function of $\chi$ and an indefinite mixed form if $\chi$ and $\psi$ are independent (Sec.~\ref{sec:scalar}). The same local change of scale assigns the bulk densities their different weights, Eq.~\eqref{scalingweights}, so that the boundary currents and the several weights of Sec.~\ref{sec:independentlaws} have a common geometric origin.

\section{Topological boundary terms}\label{sec:examples}\label{sec:Euler}

The characteristic currents singled out in Sec.~\ref{sec:origin} act instead through the curvature. They are particularly interesting in vacuum, where the Ricci tensor can vanish while the spacetime is curved, so that their activation can affect vacuum Einstein solutions, including black holes. Activating the Euler and Pontryagin boundary terms generates the scalar--Gauss--Bonnet and dynamical Chern--Simons couplings, respectively.

For the explicit surface term in this example we take the two spacelike faces of Fig.~\ref{fig:mechanism} and a unit timelike reference vector normal to them. The Euler transgression \cite{Deruelle:2018vtt,HorndeskiDiv} gives a regular current $C_E^\mu$, independent of any scalar field, whose flux through the faces is the Euler surface term of Ref.~\cite{Myers:1987yn} (App.~\ref{app:euler}). Keeping the Einstein--matter density conservative, we consider two boundary terms whose weights depend on one scalar $\chi$, a kinetic flux and a fixed Euler current:
\begin{align}
 \psi_K&=e^{\chi}, &2\kappa V_K^\mu&=Z(\chi)e^{-\chi}\nabla^\mu\chi,\nonumber\\
 \psi_G&=c+\frac{f(\chi)}{\ell_G^2}, &2\kappa V_G^\mu&=\ell_G^2C_E^\mu,\label{kineticEuler}
\end{align}
where $Z(\chi)$ is the kinetic coefficient, $f(\chi)$ the Euler coupling and $\ell_G$ a length. We choose the constant $c$ so that $\psi_G>0$. Under Herglotz's principle, Eq.~\eqref{multiple} yields the Einstein--scalar--Gauss--Bonnet (ESGB) action \cite{Antoniou2018}
\begin{align}
 I_{\rm ESGB}&=I_{\rm GR}+\frac1{2\kappa}\vol\big[-Z(\nabla\chi)^2+f\,\GB\big]\nonumber\\
 &-\frac1{2\kappa}\surf f\,C_E^\mu\dd\Sigma_\mu.\label{ESGB}
\end{align}
The constant $c$ drops out and the reference vector does not enter the interior equations. The flux in Eq.~\eqref{ESGB} comes from integrating $-C_E^\mu\partial_\mu f$ by parts and already supplies the Dirichlet completion of the Euler coupling \cite{Padilla:2012ze,Julie:2020vov}. Its scalar variation is proportional to $f'\delta\chi$. The bulk coupling uses only $\nabla_\mu C_E^\mu=\GB$. For other boundaries one must compare this flux with the surface term required by the chosen boundary data.

For $Z=Z_0>0$, $c=1$ and $f(\chi)=\beta\chi^2/2$ with $\beta>0$, Eq.~\eqref{ESGB} reproduces the quadratic scalarization model \cite{Silva:2017uqg,Doneva:2017bvd,Doneva:2022ewd}. We refer to the corresponding pair $(\psi_K,\psi_G)$ as the minimal ESGB weights. At $\chi=0$ both weights equal unity, but only the Euler weight is stationary in field space, since $\psi_G'(0)=0$ and $\psi_K'(0)=1$. For $\Lambda=0$, Schwarzschild is then a vacuum solution with vanishing Herglotz covectors. We return to its stability in Sec.~\ref{sec:unified}.

The Pontryagin density admits an analogous construction. We denote the bulk Lagrangian of $I_H$ by $L_H$ and equality up to a divergence with matched flux by $\simeq$. With boundary-only dissipation, the weight $\psi=1+\chi>0$ and the current $2\kappa V^\mu=Z_0\nabla^\mu\chi+\ell_P^2C_P^\mu$, where $\ell_P$ is the Pontryagin coupling length, we obtain
\begin{equation}
 2\kappa L_H\simeq R-2\Lambda-Z_0(\nabla\chi)^2+\ell_P^2\chi\mathcal P_g+2\kappa L_m.\label{CSactivation}
\end{equation}
This is dynamical Chern--Simons gravity \cite{Alexander:2009tp}, interpreted as an effective theory, with $\chi$ a pseudoscalar; its Dirichlet completion is discussed in Ref.~\cite{Grumiller:2008ie}. The weight $1+\chi$ then has no definite parity, but it enters the action only through its gradient, and both activated terms are parity even. Since parity maps $\chi$ to $-\chi$, a domain on which the weight is positive for $\chi$ and for its parity image is $|\chi|<1$, and the effective theory is restricted to it. The constant-scalar branch now requires $\mathcal P_g=0$, which holds for spherical symmetry and in homogeneous cosmology but not for Kerr. Rotating black holes necessarily excite the Herglotz scalar \cite{Yunes:2009hc}.

Finally, following the Euler density along a conformal change of the metric fixes the relative coefficients of a nonlinear scalar interaction. Averaging the boundary current generated along the conformal path (App.~\ref{app:euler}) and activating it with boundary-only dissipation and $\psi=1+\chi$ gives, with $v_\mu=\partial_\mu\chi$ and $v^2=v_\mu v^\mu$,
\begin{equation}
 2\kappa L_{\rm act}\simeq a\big[\chi\GB+4G^{\mu\nu}v_\mu v_\nu-4v^2\Box\chi+2(v^2)^2\big],\label{conformalEGBactivation}
\end{equation}
where $a$ is a squared length. This is the scalar--tensor interaction of regularized four-dimensional Gauss--Bonnet gravity and the Euler part of the dilaton Wess--Zumino action \cite{Lu:2020iav,Hennigar:2020lsl,Fernandes:2020nbq,Schwimmer:2010za,Komargodski:2011vj,Baume:2013ika}. Here the boundary current is constructed in four dimensions, without dimensional continuation, and is regular at vanishing scalar gradient. The relative coefficients come from the uniform average along the conformal path, the same integration by which anomaly matching produces the Wess--Zumino action (App.~\ref{app:euler}). As for the regularized theory itself, the interaction provides no quadratic scalar kinetic term about flat spacetime at constant scalar.

\section{Scalar--tensor gravity}\label{sec:scalar}\label{sec:reconstruction}

The scalar fluxes supply kinetic energy, and together with the Ricci and vacuum weights they generate the general scalar--tensor theories. We begin with a single law shared by the Einstein density $L_E=(R-2\Lambda)/(2\kappa)$ and the flux $2\kappa V^\mu=\nabla^\mu W(\psi)$, with conservative matter. Its reduced action is
\begin{align}
 I_{\rm ST}&=\frac1{2\kappa}\vol\Big[\psi(R-2\Lambda)-\frac{\omega(\psi)}{\psi}(\nabla\psi)^2\Big]\nonumber\\
 &+S_{\rm GR}[\psi]+I_m,\quad\omega(\psi)=\psi W'(\psi).\label{BDaction}
\end{align}
The logarithmic current \eqref{conformalcurrent} gives Brans--Dicke gravity with constant $\omega=\omega_0$ \cite{Brans:1961sx}, and no current gives $\omega=0$. In terms of the covector, the vacuum density is $\psi(R-2\Lambda-\omega_0\lambda_\mu\lambda^\mu)/(2\kappa)$: Brans--Dicke gravity is GR whose action is accumulated with the weight $\psi$, together with the activated square \eqref{selfactivation} of its rate of dissipation. The canonical momenta display both sources of scalar inertia. Denoting the momenta conjugate to $\psi$ and $h_{ij}$ by $p_\psi$ and $\pi^{ij}$, respectively, and the scalar velocity by $v=n^\mu\partial_\mu\psi$, we obtain
\begin{equation}
 \psi p_\psi-h_{ij}\pi^{ij}=\frac{\sqrt h}{2\kappa}(2\omega+3)\,v,\label{momentum}
\end{equation}
so that the familiar condition $2\omega+3>0$ \cite{Damour:1992we,OlmoHamilton,Gionti} combines the contribution $2\omega$ of the activated current with the contribution $3$ of Ricci mixing.

In vacuum, for the logarithmic current, the theory with a varied weight can even be written as an autonomous Herglotz theory, with no explicit scalar. For $\omega_0\neq0$ we introduce the momentum $\sigma^\mu=\omega_0\lambda^\mu/\kappa$ conjugate to the covector and obtain the standard Herglotz equations with action-dependent Lagrangian $\mathcal L^H$ \cite{Bell:2025kxx,mm8c-93v9}
\begin{gather}
 \nabla_\mu\sigma^\mu=\mathcal L^H,\quad\lambda_\mu=\frac{\partial\mathcal L^H}{\partial\sigma^\mu},\nonumber\\
 \mathcal L^H=L_E+\frac{\kappa}{2\omega_0}\sigma_\mu\sigma^\mu,\label{autonomousBD}
\end{gather}
which follow from a constrained functional rather than from an ordinary action with density $\mathcal L^H$; for $\lambda_\mu=-\partial_\mu\ln\psi$ with $\psi>0$, the first equation is the scalar variation of Eq.~\eqref{BDaction} written in terms of $\sigma^\mu$. Vacuum Brans--Dicke gravity is thus GR with an action dependence quadratic in the action current, and its scalar polarization is encoded in that current. At $\omega_0=-3/2$, where $2\omega_0+3=0$ and the scalar carries no degree of freedom, the theory with $\Lambda=0$ is GR for the metric $\psi g_{\mu\nu}$, and Eq.~\eqref{autonomousBD} becomes the Herglotz Lagrangian obtained for GR in Ref.~\cite{Sloan:2024kzb} by reduction under dynamical similarity, with the weight as conformal factor and the conformal frame fixed there by a metric of unit determinant.

A shared law correlates the coupling functions: with the logarithmic current the kinetic coefficient is fixed by the Ricci weight, and a vacuum density sharing it gives a potential proportional to it. Independent laws remove these correlations without introducing additional fields. Let one scalar $\chi$ determine three weights: $F(\chi)$ for the Ricci density, $\psi_\Lambda(\chi)$ for a part $-\Lambda_v/\kappa$ of the vacuum density, and $\psi_D(\chi)$ for the flux $2\kappa V_D^\mu=b_D(\chi)\nabla^\mu\chi$, with matter and the rest of the vacuum density conservative. Equation~\eqref{multiple} gives the general two-derivative scalar--tensor action \cite{Faraoni:2004pi,Quiros:2019ktw}
\begin{align}
 I_H&=\frac1{2\kappa}\vol\big[F(\chi)R-Z(\chi)(\nabla\chi)^2-2U(\chi)\big]\nonumber\\
 &+S_{\rm GR}[F]+I_m,\label{generalSTaction}
\end{align}
with $Z=b_D\psi_D'$ and $U=\Lambda+\Lambda_v(\psi_\Lambda-1)$. Any smooth $Z$ and any smooth positive $F$ can be obtained, and an arbitrary potential follows from two opposite vacuum densities with positive weights. The nonminimal coupling is the integrated response of the Ricci weight, since its covector is $\lambda^{(R)}_\mu=-\partial_\mu\ln F$, and $F/\kappa$ is the effective squared Planck mass. The kinetic coefficient is the activated flux, and the potential is determined by the weight of the vacuum density; it cannot come from a boundary term alone, because a regular activated term vanishes at constant scalar in flat spacetime. The scalar is a genuine degree of freedom rather than an auxiliary Herglotz variable: in the Einstein frame its kinetic coefficient is $Z/F+\tfrac32(F'/F)^2$, and when this is positive the theory is Einstein gravity coupled to a canonical scalar, with two tensor modes and one scalar mode.

Writing $u=n^\mu\nabla_\mu\chi$ and $\mathcal E_\chi=(2\kappa/\sqrt{-g})\,\delta I_H/\delta\chi$ in the interior, we find that varying $\chi$ in Eq.~\eqref{generalSTaction} gives
\begin{align}
 \delta_\chi I_H&=\frac{1}{2\kappa}\vol\mathcal E_\chi\,\delta\chi\\
 &+\frac{1}{\kappa}\surf\dd^3x\,\epsilon\sqrt{|h|}\,(F'K-Zu)\,\delta\chi .
\end{align}
The $F'K$ term comes from $S_{\rm GR}[F]$ and $-Zu$ from the kinetic term. Both multiply $\delta\chi$, so the surface integral vanishes and stationarity requires
\begin{equation}
 2Z\Box\chi+Z'(\nabla\chi)^2+F'R-2U'=0 .
\end{equation}
At fixed metric there is no term proportional to $\delta u=n^\mu\nabla_\mu\delta\chi$ in the surface variation, so $S_{\rm GR}[F]$ suffices \cite{Dyer:2008hb,Padilla:2012ze}. The same holds for a kinetic density $P(\chi,X)$ with $X=-\tfrac12(\nabla\chi)^2$.

The construction extends to regular local derivative interactions through a single identity. For the target scalar--tensor Lagrangian $L_{\rm ST}$ we write $\mathscr L=2\kappa L_{\rm ST}$, removing the overall factor $1/(2\kappa)$. We assume that $\mathscr L$ depends smoothly on $\chi$, its first and second derivatives and the geometric data, and denote by $\mathscr L_0$ its value at vanishing scalar derivatives. The latter must be supplied separately, by the Ricci and vacuum weights for $F(\chi)R-2U(\chi)$ and by characteristic currents for couplings such as $f(\chi)\GB$ and $\chi\mathcal P_g$. We can construct, for any positive weight with nonvanishing field derivative, a boundary current $V_D^\mu$ and a vector $Y^\mu$ such that
\begin{equation}
 \mathscr L=\mathscr L_0-2\kappa V_D^\mu\partial_\mu\psi_D+\nabla_\mu Y^\mu\label{generalrecon}
\end{equation}
holds off shell.

\begin{table*}[t!]
\caption{Scalar--tensor interactions generated by activated boundary terms. Each row specifies the weight assignment and the boundary current; the Herglotz equation of each current has the ordinary source $\nabla_\mu V^\mu$ (plus the indicated ordinary density if the weight is shared). The last column gives the resulting gravitational density in units of $1/(2\kappa)$, up to divergences with matched flux. Here $L_H^{\rm grav}=L_H-L_m$ and $P$ and $G_3$ are functions of $\chi$ and $X$. A prime denotes differentiation with respect to the scalar and $P_{,X}=\partial P/\partial X$. The Einstein--Hilbert and matter densities are conservative unless stated otherwise.}\label{tab:reconstruction}
\small
\setlength{\tabcolsep}{4pt}
\renewcommand{\arraystretch}{1.35}
\begin{ruledtabular}
\begin{tabular}{p{0.21\textwidth}p{0.2\textwidth}p{0.27\textwidth}p{0.24\textwidth}}
Theory or interaction & Weight assignment & $2\kappa V^\mu$ & $2\kappa L_H^{\rm grav}$ or contribution \\
\hline
Brans--Dicke \cite{Brans:1961sx} & $\psi=\chi>0$ shared with $L_E$ & $\dfrac{\omega(\chi)}{\chi}\nabla^\mu\chi$ & $\chi(R-2\Lambda)-\dfrac{\omega}{\chi}(\nabla\chi)^2$ \\
Two-derivative scalar--tensor (quintessence, regular metric $f(R)$) & $F$ on Ricci, $\psi_\Lambda$ on split vacuum, $\psi_D$ on current & $\dfrac{Z}{\psi_D'}\nabla^\mu\chi$ & $FR-Z(\nabla\chi)^2-2U$ \\
$k$-essence (derivative part) & $\psi_D$ on current & $\dfrac{\widehat P}{2\psi_D'}\nabla^\mu\chi$, $\widehat P=\int_0^1P_{,X}(\chi,tX)\dd t$ & $P(\chi,X)-P(\chi,0)$ \\
Cubic Horndeski, kinetic braiding \cite{Deffayet:2010qz,Pujolas:2011he} & $\psi_D$ on current & $-\dfrac{\nabla^\mu G_3}{\psi_D'}$ & $-G_3\Box\chi$ \\
Scalar--Gauss--Bonnet & $\psi_D$ on current, or Eq.~\eqref{kineticEuler} & $\dfrac{Z\nabla^\mu\chi+f'C_E^\mu}{\psi_D'}$ & $-Z(\nabla\chi)^2+f\GB$ \\
Dynamical Chern--Simons & $\psi=1+\chi>0$ on current & $Z_0\nabla^\mu\chi+\ell_P^2C_P^\mu$ & $-Z_0(\nabla\chi)^2+\ell_P^2\chi\mathcal P_g$ \\
Regularized 4D Gauss--Bonnet & $\psi=1+\chi>0$ on current & conformal Euler current (App.~\ref{app:euler}) & Eq.~\eqref{conformalEGBactivation} \\
Quartic/quintic Horndeski, quadratic/cubic DHOST (derivative parts) & $\psi_D$ on current & Eq.~\eqref{generalcurrent} & $\mathscr L-\mathscr L_0$, Eq.~\eqref{generalrecon} \\
\end{tabular}
\end{ruledtabular}
\end{table*}

To see this, write $v_\mu=\nabla_\mu\chi$ and $H_{\mu\nu}=\nabla_\mu\nabla_\nu\chi$, and suppose that the domain of $\mathscr L$ contains the segment $(tv,tH)$, $0\le t\le1$. The chain rule along the segment gives
\begin{equation}
 \mathscr L-\mathscr L_0=P^\mu v_\mu+Q^{\mu\nu}H_{\mu\nu},\label{jetdecomp}
\end{equation}
where the coefficients are the averages along the segment,
\begin{equation}
 \begin{aligned}
 P^\mu&=\int_0^1\dd t\,\left.\frac{\partial\mathscr L}{\partial v_\mu}\right|_{(tv,tH)},\\
 Q^{\mu\nu}&=\int_0^1\dd t\,\left.\frac{\partial\mathscr L}{\partial H_{\mu\nu}}\right|_{(tv,tH)} .
 \end{aligned}\label{jetaverages}
\end{equation}
Integrating the Hessian term by parts, with $Y^\mu=Q^{\mu\nu}v_\nu$, and choosing any positive weight with $\psi_D'\neq0$ together with the current
\begin{equation}
 2\kappa V_D^\nu=\frac{\nabla_\mu Q^{\mu\nu}-P^\nu}{\psi_D'},\label{generalcurrent}
\end{equation}
one obtains Eq.~\eqref{generalrecon}. The only division is by the field-space derivative $\psi_D'$. Further integrations by parts extend the construction to symmetrized higher derivatives and several scalars.

The derivative interactions are thus generated by an activated boundary term, and the current is regular even where the scalar gradient vanishes, as on the Einstein backgrounds of Sec.~\ref{sec:unified}. Table~\ref{tab:reconstruction} applies the identity to familiar theories. For Horndeski \cite{Horndeski:1974wa,Deffayet:2011gz,Kobayashi:2011nu,Kobayashi:2019hrl} and DHOST theories \cite{Langlois:2015cwa,Langlois:2015skt,BenAchour:2016cay,BenAchour:2016fzp,Langlois:2017mxy,Langlois:2018dxi}, the reconstructed and target actions have the same equations, constraints and degrees of freedom once their surface terms and admissible variations agree. The derivative order of a current does not fix that of the field equations: a current proportional to $(\Box\psi)\nabla^\mu\psi$ has a divergence with third derivatives, yet its activation is the cubic Galileon, whose equations are of second order \cite{Nicolis:2008in}. The construction neither cures a ghost of the target nor creates a healthy scalar in a degenerate theory, and it does not cover singular or nonlocal interactions or arbitrary zero-derivative curvature functions.

Equation~\eqref{generalrecon} reproduces the target Lagrangian only up to the divergence $\nabla_\mu Y^\mu$, which does not change the field equations but leaves a flux through $\partial\mathcal M$. Such surface terms matter for the same reason as the York--Gibbons--Hawking term in GR. An interaction with second derivatives of $\chi$ leaves on the boundary the variation of the normal derivative $u=n^\mu\nabla_\mu\chi$. Fixing $\chi$ does not fix $u$, so a surface term is needed to cancel this variation \cite{Padilla:2012ze}. A natural question to ask is: Does the boundary current already provide it? In general, the current itself can supply what is missing. To see such, let $w$ be the surface density that is still needed once $S_{\rm GR}[F]$ and the flux of $Y^\mu$ are taken into account. For the cubic, quartic and quintic Horndeski interactions it is at least quadratic in the scalar gradient, $w=w^{\mu\nu}\nabla_\mu\chi\nabla_\nu\chi$ with $w^{\mu\nu}$ regular, up to a total derivative on the boundary. Let $N^\mu$ be a smooth extension of $\epsilon n^\mu$ supported near a non-null face. By the product rule, every term of $\nabla_\mu(N^\mu w)$ contains a factor $\nabla_\nu\chi$, so this divergence is itself an activated term,
\begin{equation}
 -2\kappa\,\Delta V_D^\mu\,\partial_\mu\psi_D=\nabla_\mu(N^\mu w),\label{surfacecurrent}
\end{equation}
with a regular $\Delta V_D^\mu$. For symmetric $w^{\mu\nu}$ one can take $2\kappa\psi_D'\Delta V_D^\nu=-\nabla_\mu(N^\mu w^{\nu\rho})\nabla_\rho\chi-2w^{\nu\rho}N^\mu\nabla_\mu\nabla_\rho\chi$. Adding $\Delta V_D^\mu$ to the current leaves the interior equations unchanged and gives precisely the missing surface term. A single boundary current therefore generates both the interaction and the surface term that makes its Dirichlet problem well defined, and both disappear together under Hamilton's principle. The same holds for DHOST theories whenever their surface action and boundary data are known and $w$ has this form.

Furthermore, the reconstruction shows what can be represented when the currents and weights are chosen freely. A more restrictive question concerns how many scalars with positive kinetic energy a fixed set of weights can support, for currents linear in scalar gradients with coefficients depending only on the scalars. Consider first two independent fields: a Ricci weight $F(\psi)$ and the flux of a second scalar $\chi$, activated by the weight $\psi$. By the mixed form found at the end of Sec.~\ref{sec:origin}, the kinetic matrix has negative determinant whenever the flux is present, so one of the two scalars is a ghost irrespective of Ricci mixing, whereas identifying $\chi=\psi$ before variation gives a single coefficient that can be positive. In general, take $N$ first-derivative currents $2\kappa V_I^\mu=b_{Ia}(\phi)\nabla^\mu\phi^a$ for $n$ scalars, a Ricci weight $F>0$, conservative matter and a potential from the vacuum weights. We write $F_{,a}=\partial F/\partial\phi^a$ and use parentheses for symmetrization with unit weight. The Einstein-frame field-space metric is $\mathcal Z_{ab}/F$ \cite{Damour:1992we,Kaiser:2010ps,Kuusk:2015dda}, with
\begin{equation}
 \mathcal Z_{ab}=\sum_I\psi_{I,(a}b_{I\,b)}+\frac{3}{2F}F_{,a}F_{,b}.\label{generalM}
\end{equation}
Let $r$ be the number of independent weight differentials among $\dd F,\dd\psi_1,\ldots,\dd\psi_N$, a number invariant under field redefinitions and constant rescalings. Let $v^a$ be a field-space direction annihilated by $\dd F$ and by all the $\dd\psi_I$. Every term of Eq.~\eqref{generalM} contains one of these differentials, so $\mathcal Z_{ab}v^av^b=0$, and the kinetic form vanishes when restricted to this subspace, whose dimension is $n-r$. A subspace on which the form is positive definite intersects this null subspace only at the origin, so the number $n_+$ of positive kinetic directions satisfies
\begin{equation}
 n_+\le r.\label{lawrankbound}
\end{equation}
The bound is sharp, since $b_{Ia}=c_I\psi_{I,a}$ with $c_I>0$ gives a sum of squares of rank $r$. Full rank is therefore necessary and sufficient for there to be currents of this form that give all scalars positive kinetic energy on a regular domain.

The rank has a direct dissipative meaning. Compare two homogeneous histories with the same scalar data at $t$ and final data differing by $v^a$. To first order the logarithms of the transfer factors \eqref{transferfactor} differ by $\delta\ln\mathcal D_I=-\psi_{I,a}v^a/\psi_I$, so $r$ counts the independent first-order responses of the action transfer. Unlike the usual positivity test of a given kinetic matrix, Eq.~\eqref{lawrankbound} restricts every kinetic matrix of the form \eqref{generalM} that a prescribed set of weights can generate.

\section{Dissipation and the exchange of energy--momentum}\label{sec:gwtransfer}

The theories constructed so far are characterized by their laws of dissipation, that is, by their weights. This section determines what these weights do physically, how they are related to the exchange of energy and momentum, and which of them can be measured.

\subsection{Weights and the exchange of energy--momentum}\label{sec:exchange}

The most direct characterization of a weight follows from Eq.~\eqref{multiple}. At fixed fields and weights, a change of the boundary current with compact support in the interior leaves the ordinary action unchanged, whereas the dissipative action responds with the local coefficient
\begin{equation}
 \frac{1}{\sqrt{-g}}\frac{\delta I_H}{\delta V_I^\mu}=\psi_I\lambda_{I,\mu}=-\partial_\mu\psi_I.\label{boundarysusceptibility}
\end{equation}
Test currents thus measure $-\partial_\mu\psi_I$. Given the weight at one point of each connected component, this determines the weight and its covector, including when the latter is null.

Furthermore, the relation with energy and momentum follows from diffeomorphism invariance. Consider a contribution $I$ whose completed reduced action is a functional of the metric and the weight $\psi_I$, with no external structure in the interior. The scalars enter only through $\psi_I$. Denote its Euler--Lagrange derivatives with respect to $g^{\mu\nu}$ and $\psi_I$, per unit invariant volume, by $-T^{(I)}_{\mu\nu}/2$ and $E_I$, respectively. Invariance of the reduced action under diffeomorphisms of compact support in the interior gives, without using any field equation,
\begin{equation}
 \nabla^\mu T^{(I)}_{\mu\nu}=E_I\,\partial_\nu\psi_I=-\psi_IE_I\,\lambda_{I,\nu}.\label{exchangelaw}
\end{equation}
For the matter contribution of Sec.~\ref{sec:independentlaws}, Eq.~\eqref{exchangelaw} holds on the matter equations with $E_m=L_m$. Each such contribution exchanges energy--momentum with the rest of the system along its Herglotz covector. Where the covector is timelike, an observer moving along it sees the contribution exchange energy but no momentum. The magnitude of the exchange is set by $\psi_IE_I$, the response of the action of the contribution to a local logarithmic change of its weight. The sign of the covector alone does not fix the direction of the exchange, and the exchanges cancel on the coupled field equations, while the individual stress tensors depend on the decomposition and are not unique local gravitational energy densities. The nonconservation of partial stress tensors, which in Rastall, $f(R,T)$ and energy-diffusion models is postulated or follows from a coupling between matter and curvature \cite{Rastall:1972swe,Harko:2011kv,Josset:2016vrq,Velten:2021xxw}, acquires here a variational origin and a direction. If the background has a Killing vector $\xi^\mu$, choose coordinates adapted to it, $\xi=\partial_t$. The Killing energy on a closed slice $\Sigma_t$ with future-directed unit normal $n^\mu$ is $\mathcal E_I=\int_{\Sigma_t}\dd^3x\sqrt h\,T^{(I)}_{\mu\nu}n^\mu\xi^\nu$. Contracting Eq.~\eqref{exchangelaw} with $\xi^\nu$ and using Killing's equation gives
\begin{equation}
 \frac{\dd\mathcal E_I}{\dd t}=-\int_{\Sigma_t}\dd^3x\sqrt{-g}\,E_I\,\mathcal L_\xi\psi_I.\label{killingbalance}
\end{equation}
Here $\mathcal L_\xi\psi_I=\xi^\nu\partial_\nu\psi_I$ is the Lie derivative of the weight. A contribution whose weight is invariant under the symmetry conserves its own Killing energy. For a damped oscillator with kinetic energy $T$, potential $U(q)$ and $E=T+U$, Eq.~\eqref{killingbalance} gives $\dd(e^{\gamma t}E)/\dd t=-\gamma e^{\gamma t}(T-U)$. The weighted energy can increase even though $\dot E=-2\gamma T\leq0$ for $\gamma>0$.

For the scalar flux of Eq.~\eqref{conservativegradient}, Eq.~\eqref{exchangelaw} is the familiar nonconservation of a scalar stress tensor off its field equation. For the Euler contribution of Eq.~\eqref{kineticEuler}, the stress tensor of the Gauss--Bonnet coupling is not conserved, and the energy it gives up is absorbed by the kinetic contribution through the scalar equation. In spatially flat Friedmann--Lema\^itre--Robertson--Walker (FLRW) spacetime, $\GB=24H^2\ddot a/a$, with $a(t)$ the scale factor, $H=\dot a/a$ and dots denoting cosmic time derivatives. For homogeneous $\chi$ and $Z=Z_0$ this exchange drives the kinetic transfer factor $\mathcal D_K(t_i,t)=\psi_K(t_i)/\psi_K(t)=e^{\chi(t_i)-\chi(t)}$,
\begin{equation}
 \big(\partial_t^2+3H\partial_t\big)\ln\mathcal D_K(t_i,t)=-\frac{12f'H^2}{Z_0}\frac{\ddot a}{a},\label{curvaturetransferdynamics}
\end{equation}
with a source whose sign for $Z_0>0$ and $H\ne0$ is that of $-f'\ddot a$, although the Einstein--Hilbert and matter densities are conservative. Attenuation can turn into amplification, and no monotonic loss of energy is implied. For the Ricci contribution of Eq.~\eqref{generalSTaction}, Eq.~\eqref{exchangelaw} reproduces the known identity $\nabla^\mu T^{(R)}_{\mu\nu}=R\,\partial_\nu F/(2\kappa)$, and the Ricci weight has a thermodynamic interpretation. 

Moreover, in the first-order thermodynamics of scalar--tensor gravity, the contribution of the scalar field to the metric equations admits an imperfect-fluid description wherever $\nabla_\mu F$ is timelike \cite{Faraoni:2021lfc,Faraoni:2021jri,Giusti:2021sku,Pereira:2026hpi}. The fluid has four-velocity $u^\mu=\epsilon_F\nabla^\mu F/\sqrt{-\nabla_\alpha F\nabla^\alpha F}$, with $\epsilon_F=\pm1$ chosen so that $u^\mu$ is future directed, and shear viscosity $-\mathcal K\mathcal T/2$, where $\mathcal K\mathcal T$ is the signed product of the thermal conductivity and temperature. In our formulation, both the velocity and the thermal properties of the fluid are determined by the Ricci weight
\begin{equation}
 \lambda^{(R)}_\mu=-\kappa\,\mathcal K\mathcal T\,u_\mu,\quad
 \mathcal K\mathcal T=\epsilon_F\frac{\sqrt{-\nabla_\alpha F\nabla^\alpha F}}{\kappa F}.
 \label{thermalricci}
\end{equation}
The Herglotz covector of the Ricci contribution thus acquires a thermodynamic interpretation. Its projection along the fluid flow gives $\kappa\mathcal K\mathcal T$, and the approach to thermal equilibrium as $\nabla_\mu F\to0$ \cite{Giardino:2022sdv,Faraoni:2022doe,Faraoni:2025alq} corresponds to the disappearance of dissipation in the Ricci sector.

\subsection{Gravitational waves}\label{sec:gw}

Consider the two-derivative theory \eqref{generalSTaction} on spatially flat FLRW with no tensor anisotropic stress. We write $g_{ij}=a^2(\delta_{ij}+h_{ij})$, where $h_{ij}$ now denotes the transverse traceless tensor perturbation and spatial indices on it are contracted with $\delta^{ij}$. In this class only the Ricci contribution supplies the kinetic and gradient terms of the tensor modes. Using the background equations, their quadratic reduced action takes the familiar form \cite{Kobayashi:2011nu,Bellini:2014fua}
\begin{equation}
 I_T^{(2)}=\frac{1}{8\kappa}\int\dd t\,\dd^3x\,a^3F\Big[\dot h_{ij}\dot h_{ij}-\frac{\partial_kh_{ij}\,\partial_kh_{ij}}{a^2}\Big],\label{tensoraction}
\end{equation}
which is precisely the Einstein action for tensor perturbations weighted by the Ricci weight $F=\psi_R$. In the present formulation this is the field-theoretic counterpart of the Caldirola--Kanai action \cite{Caldirola,Kanai:1948dfb} of Eq.~\eqref{mechanicalreduction}, with $a^3$ accounting for the expansion of the spatial slices and $F$ playing the role of $e^{\gamma t}$. Varying Eq.~\eqref{tensoraction} gives the gravitational-wave propagation equation \cite{DeFelice:2010aj,Saltas:2014dha}
\begin{equation}
 \ddot h_{ij}+\big(3H-\lambda^{(R)}_0\big)\dot h_{ij}-a^{-2}\partial_k\partial_kh_{ij}=0,\quad\lambda^{(R)}_0=-\frac{\dot F}{F},\label{tensorlaw}
\end{equation}
so that each Fourier mode behaves as an oscillator whose friction receives two contributions, one from the expansion of the Universe and the other from the dissipation of the Ricci contribution to the action.

For wavelengths short compared with the background scales, the variable $a\sqrt F\,h_{ij}$ oscillates with constant amplitude in conformal time, so that $h_{ij}\propto(a\sqrt F)^{-1}$ \cite{Saltas:2014dha,Belgacem:2017ihm,BelgacemStandardSirens2018,Pereira:2026cum}. The observed strain is inversely proportional to the gravitational-wave luminosity distance $d_L^{\rm GW}$. Denoting the electromagnetic luminosity distance by $d_L^{\rm EM}$ and the running of the effective squared Planck mass by $\alpha_M=\dd\ln F/\dd\ln a$ \cite{Bellini:2014fua}, we obtain
\begin{gather}
 \lambda^{(R)}_0=-\alpha_MH,\\
 \frac{d_L^{\rm GW}}{d_L^{\rm EM}}=\mathcal D_R(t_z,t_0)^{-1/2}=\sqrt{\frac{F(t_0)}{F(t_z)}},\label{straintransfer}
\end{gather}
where $t_z$ and $t_0$ are the times of emission and observation \cite{Belgacem:2017ihm,BelgacemStandardSirens2018}. Electromagnetic waves belong to the matter contribution, which obeys Hamilton's principle, and propagate without this factor. A standard siren therefore compares the transfer factor of the Ricci weight with the unit transfer factor of matter. Neither relation is new as a scalar--tensor result. What the present construction adds is their origin: the distance ratio is the inverse square root of the same transfer factor that weights the action in the variational principle. A measured distance ratio, together with the expansion history, therefore determines the Ricci weight relative to its present value, $F(t_z)/F(t_0)$, within the two-derivative class, subject to the usual calibration of the sources \cite{Lagos:2019kds,DalangFleuryLombriser2020}.

Additionally, the friction also has a local mechanical meaning, which connects the variational covector with the thermodynamic description of Sec.~\ref{sec:exchange}. A tensor wave gives the flow $u^\mu$ of Eq.~\eqref{thermalricci} a shear $\sigma_{\mu\nu}$ without changing, at first order, its expansion, its heat flux or $\mathcal K\mathcal T$, and the shear stress $\mathcal K\mathcal T\sigma_{\mu\nu}$ of the effective fluid does work on this deformation \cite{Pereira:2026cum}. The fluid is defined in the Jordan frame, which the present construction singles out as the frame in which matter carries unit weight. Let $\mathcal P_T$ be the rate of this work per unit volume and $\mathcal E_T$ the energy density of the wave normalized as in GR, without the factor $F$. With $\sigma_{ij}=a^2\dot h_{ij}/2$ to first order, we have\cite{Pereira:2026cum}
\begin{equation}
 \begin{aligned}
 \mathcal P_T&=\mathcal K\mathcal T\,\sigma_{\mu\nu}\sigma^{\mu\nu},\\
 \mathcal E_T&=\frac{1}{8\kappa}\left(\dot h_{ij}\dot h_{ij}
 +\frac{\partial_k h_{ij}\partial_k h_{ij}}{a^2}\right).
 \end{aligned}\label{tensorworkenergy}
\end{equation}
For a propagating wave the two terms in $\mathcal E_T$ have equal cycle averages to leading order in the short-wavelength limit. Denoting this average by angular brackets, we find $\langle\mathcal P_T\rangle/\langle\mathcal E_T\rangle=\kappa\,\mathcal K\mathcal T$ \cite{Pereira:2026cum} and combining this ratio with Eqs.~\eqref{thermalricci} and \eqref{tensorlaw}, we obtain
\begin{equation}
 \lambda^{(R)}_0=-\frac{\dot F}{F}=-\alpha_MH=\kappa\,\mathcal K\mathcal T=\frac{\langle\mathcal P_T\rangle}{\langle\mathcal E_T\rangle}.\label{shearwork}
\end{equation}
The rate of dissipation in the variational principle, the running of the Planck mass, the thermal product $\mathcal K\mathcal T$ of the scalar--tensor fluid and the work done on a gravitational wave are thus expressions of a single quantity: the time component of the Ricci covector is the work that the fluid does on the wave per unit time and per unit wave energy. Its integral from emission to observation is $\ln\mathcal D_R(t_z,t_0)$, so the distance ratio \eqref{straintransfer} is the exponential of minus half the accumulated work. Relative to GR for the same expansion history, the wave is amplified when $F$ decreases and the fluid does positive work, and damped when $F$ increases. The work is an exchange, not an absorption. The reduced action \eqref{tensoraction} weights the energy of the wave by $F$, and with this normalization the wave action $a^3F\langle\mathcal E_T\rangle/\omega$, with $\omega$ the physical frequency, is conserved \cite{Pereira:2026cum}, as $e^{\gamma t}\langle E\rangle/\omega$ is for the damped oscillator of mechanical energy $E$. This reading requires the tensor action to be an Einstein action with a single weight, as in Eq.~\eqref{tensoraction}. It covers $f(R)$ and luminal Horndeski theories, but not quartic Horndeski interactions that also modify the gradient term of the waves \cite{Kobayashi:2011nu,Miranda:2022wkz}, so an anomalous friction alone does not establish a shear medium.

With one weight for the whole action, $F=\psi$, and the friction measures the dissipation of the whole action. With several weights it measures only that of the Ricci contribution. If the weights depend on scalars $\phi^a$,
\begin{equation}
 \alpha_MH=\sum_a\frac{F_{,a}}{F}\,\dot\phi^a,\label{multifieldalphaM}
\end{equation}
so a scalar that does not enter $F$ can evolve, and its contribution can dissipate, without affecting the waves \cite{Pereira:2026cum}. Curvature couplings can also affect wave generation. In scalar--Gauss--Bonnet gravity, compact binaries whose components have different scalar charge-to-mass ratios can emit dipole radiation, changing the phase of the signal \cite{Lyu:2022gdr}.

In Eq.~\eqref{tensoraction} the same weight multiplies the kinetic and gradient terms, so that a varying $F$ can change the friction without changing the speed of the waves. The bound on this speed from GW170817 and GRB~170817A \cite{LIGOScientific:2017zic} therefore constrains derivative interactions \cite{Baker:2017hug,CreminelliVernizzi2017,Langlois:2017dyl} without requiring $F$ to be constant. For an evolving scalar the Gauss--Bonnet coupling can change the speed of tensor modes \cite{Sakstein:2017xjx,Ezquiaga:2017ekz}, and the Chern--Simons coupling makes their propagation birefringent \cite{Alexander:2009tp}. Equations~\eqref{tensoraction}--\eqref{shearwork} refer to the two-derivative tensor sector. Near the Einstein background of the minimal ESGB weights, the transfer factors of the kinetic and Euler weights vary at first and second order in the scalar, respectively, although the linear tensor equation is that of GR. A unit distance ratio, a vanishing thermal coefficient or Einstein tensor propagation therefore does not establish the absence of dissipation.

\section{Recovery of general relativity}\label{sec:unified}

The anomalous GR limits of scalar--tensor theories are well known \cite{FaraoniIllusions1999,FaraoniCoteLimit,DamourNordtvedt,DamourNordtvedtLong,JarvGR2015,Faraoni:2025alq}. The limit we consider here is different: the disappearance of action dependence from the variational problem, with the complete Einstein action held fixed.

Consider scalar-valued weights and a history on which every weight equals one and every covector vanishes. The metric and matter equations reduce to those of GR, but the scalar variation remains. Denoting background values by a subscript $0$, we find that an Einstein--matter solution must also satisfy
\begin{equation}
 \sum_I\big[\psi_{I,a}(L_I+\nabla_\mu V_I^\mu)\big]_0=0\quad\text{for each }a,\label{groundcondition}
\end{equation}
with compatible boundary data. Stationary weights are sufficient but not necessary: the boundary-only flux of Eq.~\eqref{conservativegradient} admits every Einstein--matter solution, whereas if only $L_E=(R-2\Lambda)/(2\kappa)$ shares the weight of this flux, a constant solution for the independently varied weight also requires $R=2\Lambda$. If the entire density $L_{\rm GR}$ shares that weight, the requirement is $L_{\rm GR}=0$. Now write $\phi^a=\phi^a_0+\varphi^a$ and denote the ordinary source density by $\mathcal B_I=\sqrt{-g}\,(L_I+\nabla_\mu V_I^\mu)$ and its first variation by $\delta\mathcal B_I$. For perturbations of compact support the additional quadratic action is
\begin{equation}
 \begin{aligned}
 I^{(2)}_{\rm extra}={}&\int_{\mathcal M}\dd^4x\sum_I\Big[\tfrac12(\mathcal B_I\psi_{I,ab})_0\varphi^a\varphi^b+(\psi_{I,a})_0\varphi^a\,\delta\mathcal B_I\Big].
 \end{aligned}\label{unifiedquadratic}
\end{equation}
The Hessians $\psi_{I,ab}=\partial^2\psi_I/(\partial\phi^a\partial\phi^b)$ of the weights produce masses, while their gradients multiply the variations of the currents and of the curvature and produce kinetic terms and mixing. For the minimal ESGB weights with $\chi=0$ on the background and $\varphi=\delta\chi$, Eq.~\eqref{unifiedquadratic} gives
\begin{equation}
 I^{(2)}_\varphi=\frac1{2\kappa}\vol\big[-Z_0(\nabla\varphi)^2+\tfrac12\beta\GB\varphi^2\big],\label{GBquad}
\end{equation}
with no mixing between the scalar and the metric. On Schwarzschild, $\GB=48M^2/r^6$ with $M$ the mass in geometrized units and $r$ the areal radius, so the effective mass squared $m_{\rm eff}^2=-\beta\GB/(2Z_0)$ is negative. For sufficiently large $\beta/(Z_0M^2)$, Schwarzschild develops a growing scalar mode \cite{Silva:2017uqg,Doneva:2017bvd,Doneva:2022ewd,MacedoScalarization2019}. Since $\psi_K=e^\chi$, this mode excites the kinetic Herglotz covector, $\delta\lambda^{(K)}_\mu=-\partial_\mu\varphi$. If both contributions are instead identically conservative, the same background has no scalar equation at all. The two prescriptions share the background solution, the vanishing covectors, the Ricci weight and the linear tensor equations, and differ only in the variations of their weights: the kinetic covector varies at first order in the scalar and supplies inertia, while the stationary Euler weight varies at second order and supplies a curvature-dependent mass. Moreover, an Einstein solution with vanishing dissipation is therefore not the conservative theory. Action dependence disappears when all weights are constant on an open region of field space. The unit normalization recovers the original Einstein action. Unit values on a surface alone do not control transverse variations.

To investigate whether a dissipative theory can be brought continuously back to GR, we consider the path of weights $\psi_I^{(\varepsilon)}=1+\varepsilon(\psi_I-1)$, $0\le\varepsilon\le1$, with fixed currents. The York--Gibbons--Hawking term is linear in the Ricci weight. The surface term supplied by the current, Eq.~\eqref{surfacecurrent}, is linear in $\partial_\mu\psi_D$ and therefore scales with $\varepsilon$ like the interaction it completes. We thus obtain
\begin{equation}
 I_\varepsilon=I_{\rm GR}+\varepsilon\,(I_H-I_{\rm GR}).\label{affinecomparison}
\end{equation}
Every $\varepsilon>0$ is an exact Herglotz prescription, whose covectors vanish as $\varepsilon\to0$ on histories with bounded weight gradients. The scalar equations, however, are $\varepsilon\,\delta I_H/\delta\phi^a=0$, so a family of solutions converging smoothly as $\varepsilon\to0$ must still satisfy $\delta I_H/\delta\phi^a=0$ at its limit, a condition absent from GR, whose scalar labels are arbitrary. The endpoint removes the scalar modes rather than setting their couplings to zero.

The kinetic energy can obstruct this affine approach to GR. Along the path, the kinetic matrix \eqref{generalM} becomes
\begin{equation}
 \mathcal Z^{(\varepsilon)}_{ab}=\varepsilon C_{ab}+\frac{3\varepsilon^2}{2F_\varepsilon}F_{,a}F_{,b},\label{interpolationkinetic}
\end{equation}
where $C_{ab}=\sum_I\psi_{I,(a}b_{I\,b)}$ is the activated part of Eq.~\eqref{generalM} and $F_\varepsilon=1+\varepsilon(F-1)$. The inertia supplied by the currents vanishes linearly in $\varepsilon$, and that induced by Ricci mixing quadratically. Interestingly, we can determine exactly when the approach to GR crosses a region of negative kinetic energy. Since the contribution of Ricci mixing has rank at most one, the determinant of Eq.~\eqref{interpolationkinetic} reads
\begin{equation}
 \det\mathcal Z^{(\varepsilon)}
 =\frac{\varepsilon^n}{F_\varepsilon}
 \left[(1-\varepsilon)\det C
 +\varepsilon F\det\mathcal Z\right].
 \label{GRdeterminant}
\end{equation}
Suppose that $\mathcal Z_{ab}$ is positive definite. At fixed field values, the kinetic energy then remains positive for every $0<\varepsilon\leq1$ if and only if $C$ is positive semidefinite. Otherwise, since Ricci mixing can restore positivity in at most one direction, precisely one kinetic direction changes sign, at
\begin{equation}
 \varepsilon_c=\frac{-\det C}{F\det\mathcal Z-\det C}.
 \label{criticaldissipation}
\end{equation}
Brans--Dicke gravity with $\Lambda=0$ and $-3/2<\omega_0<0$ makes this explicit. The Ricci-flat background with unit weight solves the field equations for every $\varepsilon$, and there $C=\omega_0$ and $\mathcal Z=\omega_0+3/2$, so that $\varepsilon_c=-2\omega_0/3$. The scalar is therefore a ghost for $0<\varepsilon<\varepsilon_c$.

In some theories the parameter $\varepsilon$ does not even measure the strength of dissipation. For the minimal ESGB weights, the weights and their affine deformations are positive for all real $\chi$, and the canonical field $q=\sqrt{\varepsilon Z_0/\kappa}\,\chi$ gives the bulk Lagrangian of $I_\varepsilon$ for every $\varepsilon>0$,
\begin{equation}
 L_\varepsilon=L_{\rm GR}-\tfrac12(\nabla q)^2+\frac{\beta}{4Z_0}\,q^2\GB,\label{controlledcanonical}
\end{equation}
which is independent of $\varepsilon$. All the prescriptions with $\varepsilon>0$ therefore describe the same physical theory, and only $\varepsilon=0$ differs, because the scalar is then absent. The limit $\varepsilon\to0$ is not a limit of weak dissipation. Since the scalar does not mix with the metric at quadratic order, the linear response of the metric to ordinary sources is that of GR for every $\varepsilon$, although a propagating scalar is present at every $\varepsilon>0$: the convergence of selected metric responses does not establish the convergence of the theories.

The same discontinuity persists at the quantum level. With compatible measures, the conservative prescription $\varepsilon=0$ reproduces the path integral of GR exactly, since the complete action does not depend on $\chi$ and the scalar labels are pure gauge. On a Euclidean Einstein background let $g_E$, $\Box_E$ and $\GB_E$ denote the metric determinant, scalar Laplacian and Euler density, and set $c_G=\beta/(2Z_0)$. For boundary conditions making $-\Box_E-c_G\GB_E$ strictly positive, integrating out $q$ gives the one-loop contribution $\Delta\Gamma^{(1)}=\tfrac{\hbar}{2}\operatorname{Tr}\ln(-\Box_E-c_G\GB_E)$, the same for all $\varepsilon>0$. At second order in $c_G\GB_E$, the leading bulk logarithm in the weak-curvature expansion is the standard nonlocal form factor \cite{BarvinskyVilkovisky1990,Codello:2012kq,DonoghueElMenoufi}
\begin{equation}
 \Delta\Gamma^{(1)}\supset\frac{\hbar\,c_G^2}{64\pi^2}\int\dd^4x\sqrt{g_E}\,\GB_E\ln\Big(\frac{-\Box_E}{\mu^2}\Big)\GB_E,\label{GBnonlocal}
\end{equation}
whose dependence on the renormalization scale $\mu$ matches the $\GB^2$ term of the heat-kernel divergence and which cannot be removed by a finite local counterterm. Quantum effects of scalar--Gauss--Bonnet couplings have been studied directly \cite{GBEFT,LatoshParkESGB2024}. Here Eq.~\eqref{GBnonlocal} shows that a term vanishing identically from the Einstein action contributes to the gravitational effective action with a coefficient fixed by the classical scalarization coupling, and that this contribution does not decrease as the dissipation is weakened.

\section{Discussion and conclusions}\label{sec:conclusions}

We have shown that a large class of modified theories of gravity can be obtained without changing the complete Einstein action, by replacing Hamilton's principle with Herglotz's. A boundary term contributes nothing to the Einstein action, Eq.~\eqref{conservative}, and is invisible to Hamilton's principle. Under Herglotz's principle it leaves the bulk interaction $-V^\mu\partial_\mu\psi$, Eq.~\eqref{activationsource}, which is the central result of this paper. The reduction to the weighted action \eqref{master} is exact and holds before any field equation is imposed. Fields that are pure gauge in GR can then become dynamical, including the weight $\psi$ that governs the dissipation. Even a prescribed weight must satisfy its own field equation wherever its gradient is nonzero, as diffeomorphism invariance requires once the metric and matter equations hold, Eq.~\eqref{noether}.

For GR, this means that its formulations cease to be equivalent. The curvature, teleparallel, symmetric teleparallel and canonical formulations differ by the boundary currents of Table~\ref{tab:formulations}, which become physical as soon as the weight varies. This explains the coordinate dependence of the first Herglotz formulation of gravity, Eq.~\eqref{weightedGammaGamma}, and singles out the curvature formulation as the only one of them whose weighted density is free of reference structure.

For modified gravity, the same mechanism provides a common origin for theories that are usually introduced independently. With the Einstein--Hilbert and matter densities kept conservative, boundary terms alone generate scalar--Gauss--Bonnet gravity with spontaneous scalarization \eqref{ESGB}, dynamical Chern--Simons gravity \eqref{CSactivation}, regularized four-dimensional Gauss--Bonnet gravity \eqref{conformalEGBactivation} and, through the identity \eqref{generalrecon}, the regular derivative sectors of Horndeski and DHOST theories. Separate laws for the Ricci and vacuum densities then give the general two-derivative scalar--tensor theory \eqref{generalSTaction}. Brans--Dicke gravity shows the mechanism most clearly: the current built from the weight is activated into the square of the Herglotz covector, Eq.~\eqref{selfactivation}, so the rate of dissipation becomes the kinetic energy of the field that governs it. This common origin is also restrictive. For currents linear in scalar gradients with coefficients depending only on the scalars, the number of positive kinetic directions cannot exceed the number of independent weight differentials, Eq.~\eqref{lawrankbound}.

The weights have a direct physical meaning. A contribution whose scalar dependence enters only through its weight exchanges energy--momentum along its Herglotz covector, Eq.~\eqref{exchangelaw}. For the Ricci contribution, the rate of dissipation is at once the running of the Planck mass, the thermal product of scalar--tensor thermodynamics and the work done on a gravitational wave, Eq.~\eqref{shearwork}. It can also be measured, since the ratio of gravitational-wave to electromagnetic luminosity distances is fixed by the transfer factor of the Ricci weight, Eq.~\eqref{straintransfer}. A unit ratio does not exclude dissipation in the other contributions, which can instead appear in black-hole scalarization, dipole radiation or gravitational-wave birefringence.

The return to GR is discontinuous. An Einstein solution with vanishing Herglotz covectors is still subject to Eq.~\eqref{groundcondition}, which GR does not impose, and the path towards Hamilton's principle can cross a region of negative kinetic energy, Eq.~\eqref{interpolationkinetic}. In the quadratic scalarization model, the scalar dynamics \eqref{controlledcanonical} and its one-loop contribution \eqref{GBnonlocal} remain unchanged along this path and disappear only when Hamilton's principle is restored exactly. The choice of variational principle is therefore a physical one.

These results hold for Herglotz equations that are linear in the action current and admit an integrating factor. Within this class the construction represents modified theories rather than selecting among them, since the currents and weights must be specified. A principle that fixes them, such as the scaling symmetry behind Eq.~\eqref{conformalcurrent} or anomaly matching, would make the framework predictive. The microscopic origin of the laws, the dissipative formulations of teleparallel and canonical gravity, and the full quantum theory remain open. What is already clear is that the boundary terms discarded by Hamilton's principle contain the seeds of the derivative and topological interactions of modified gravity. Within the class established here, modified gravity can be understood not as a modification of the complete Einstein action, but as a dissipative formulation of general relativity.

\begin{acknowledgments}
We thank Jess Rutschi for useful discussions. Supported by FCT through the research grant UID/04434/2025.
\end{acknowledgments}

\section*{Tool use}
The author used ChatGPT (OpenAI, GPT-6.3) and Claude (Anthropic, Opus 5.6) to assist with literature synthesis beyond routine organization, including identifying connections across studies, and writing assistance. The author directed the AI through topic-specific prompts, critically evaluated its responses, and independently verified the generated content against the original scientific literature. All final interpretations and conclusions were reviewed and approved by the author, who takes full responsibility for the manuscript.

\appendix
\allowdisplaybreaks[4]

\section{Formulations of GR and their activated currents}\label{app:formulations}

For the Levi-Civita connection $\Gamma$, a flat torsion-free connection $\bar\Gamma$ and $\Delta^\alpha_{\mu\nu}=\Gamma^\alpha_{\mu\nu}-\bar\Gamma^\alpha_{\mu\nu}$ we have
\begin{align}
 \sqrt{-g}\,R={}&\sqrt{-g}\,g^{\mu\nu}\big(\Delta^\alpha_{\mu\beta}\Delta^\beta_{\nu\alpha}-\Delta^\alpha_{\mu\nu}\Delta^\beta_{\alpha\beta}\big)\nonumber\\
 &+\partial_\alpha\big(\sqrt{-g}\,w^\alpha\big),\nonumber\\
 w^\alpha={}&g^{\mu\nu}\Delta^\alpha_{\mu\nu}-g^{\alpha\mu}\Delta^\beta_{\mu\beta}.\label{GammaGamma}
\end{align}
In coordinates where $\bar\Gamma=0$ the first term is Einstein's $\Gamma\Gamma$ density, and Eq.~\eqref{GammaGamma} is its covariant completion with a background connection \cite{Katz:1996nr}. Since $\Delta^\alpha_{\mu\nu}$ is a tensor, both terms are covariant, and the dependence of Einstein's density on the coordinates becomes a dependence on $\bar\Gamma$. The same density is the nonmetricity scalar $Q$ of symmetric teleparallel gravity, with $Q_{\alpha\mu\nu}=\bar\nabla_\alpha g_{\mu\nu}$, $Q_\alpha=Q_\alpha{}^\mu{}_\mu$ and $\tilde Q_\alpha=Q^\mu{}_{\alpha\mu}$, for which $R=Q-\nabla_\alpha(Q^\alpha-\tilde Q^\alpha)$ \cite{BeltranJimenez:2017tkd,BeltranJimenez:2019esp}. In the teleparallel equivalent of GR the metric is built from a tetrad $e^a{}_\mu$, the torsion of the Weitzenb\"ock connection is $T^\rho{}_{\mu\nu}=e_a{}^\rho(\partial_\mu e^a{}_\nu-\partial_\nu e^a{}_\mu)$, and with $T_\mu=T^\rho{}_{\rho\mu}$ and the torsion scalar $T=\tfrac14T^{\rho\mu\nu}T_{\rho\mu\nu}+\tfrac12T^{\rho\mu\nu}T_{\nu\mu\rho}-T_\mu T^\mu$ one has $R=-T+2\nabla_\mu T^\mu$ \cite{Aldrovandi:2013wha,Bahamonde:2015zma}. In the canonical formulation, finally, a foliation with unit normal $n^\mu$, acceleration $a^\mu=n^\nu\nabla_\nu n^\mu$ and expansion $K=\nabla_\mu n^\mu$ gives $R={}^{(3)}\!R+K_{ij}K^{ij}-K^2-2\nabla_\mu(a^\mu-n^\mu K)$ \cite{Arnowitt:1962hi,Poisson:2009pwt}. We have checked these identities, with the present conventions, on explicit test geometries; the currents of Table~\ref{tab:formulations} follow from them.

\section{Euler currents}\label{app:euler}

In an orthonormal frame adapted to the unit timelike reference vector $u$ normal to the spacelike faces of Sec.~\ref{sec:Euler}, the connection $\bar\omega^{ab}=\omega^{ab}+u^bDu^a-u^aDu^b$, where $\omega$ is the Levi-Civita connection and $D$ its exterior covariant derivative, preserves $u$; its curvature lies in the subspace orthogonal to $u$, and its Euler form vanishes. With $\theta=\omega-\bar\omega$ and $\Omega_t$ the curvature of $\bar\omega+t\theta$, the Euler transgression \cite{Deruelle:2018vtt,HorndeskiDiv} gives
\begin{equation}
 \iota_{C_E}\mathrm{vol}_g=2\int_0^1\epsilon_{abcd}\,\theta^{ab}\wedge\Omega_t^{cd}\,\dd t,\label{eulertransgression}
\end{equation}
where $\iota_{C_E}$ contracts the volume form $\mathrm{vol}_g$ with $C_E^\mu$ and the Euler form is normalized to $\GB\,\mathrm{vol}_g$. The primitive is regular, independent of any scalar field, and its flux on the faces is the Euler surface term of Ref.~\cite{Myers:1987yn}. Using the balance \eqref{sectorbalance} for each Herglotz equation of Eq.~\eqref{kineticEuler}, the kinetic weight contributes $-Z(\nabla\chi)^2$ and the Euler weight contributes $-C_E^\mu\partial_\mu f=f\GB-\nabla_\mu(fC_E^\mu)$, which gives Eq.~\eqref{ESGB}.

Along the conformal path $g_{t\mu\nu}=e^{-2t\chi}g_{\mu\nu}$, $0\le t\le1$, with $v_\mu=\partial_\mu\chi$ and $H_{\mu\nu}=\nabla_\mu\nabla_\nu\chi$, the Schouten decomposition of $\GB$ and the Bianchi identity give, in four dimensions,
\begin{align}
 \sqrt{-g_t}\,\GB[g_t]&=\sqrt{-g}\,\big(\GB+\nabla_\mu J_t^\mu\big),\nonumber\\
 J_t^\mu&=-8tG^{\mu\nu}v_\nu+8t^2(v^\mu\Box\chi-H^{\mu\nu}v_\nu)\nonumber\\
 &\quad-8t^3v^2v^\mu,\label{conformalEulerpath}
\end{align}
which we have also verified explicitly on test metrics. Thus $J^\mu=J_1^\mu$ in Eq.~\eqref{scalingweights}. Averaging over $t$ with uniform measure gives the boundary current $2\kappa V^\mu=a(C_E^\mu+\bar J^\mu)$ with $\bar J^\mu=-4G^{\mu\nu}v_\nu+\tfrac83(v^\mu\Box\chi-H^{\mu\nu}v_\nu)-2v^2v^\mu$, and its activation with $\psi=1+\chi$, using $H_{\mu\nu}v^\mu v^\nu\simeq-\tfrac12v^2\Box\chi$, gives Eq.~\eqref{conformalEGBactivation}. The uniform measure is the one for which, by Eq.~\eqref{conformalEulerpath}, the activated term equals $a\chi\int_0^1\dd t\,\sqrt{-g_t}\,\GB[g_t]/\sqrt{-g}$ up to a divergence, the Euler density integrated along the conformal path. This is the integral by which anomaly matching produces the Euler part of the dilaton Wess--Zumino action, and the reason why the relative coefficients agree with it \cite{Schwimmer:2010za,Komargodski:2011vj}.

\bibliographystyle{apsrev4-2}
\bibliography{references}

\end{document}